\documentclass[11pt]{article}

\usepackage{preprintstyle}
\usepackage[utf8]{inputenc}
\usepackage{comment}
\usepackage{enumitem}
\usepackage{amsmath}

\usepackage{booktabs}

\usepackage{amsmath,amssymb,amsthm}
\usepackage{braket}
\usepackage{bm}
\usepackage{mathtools}
\usepackage{empheq}

\newcommand{\lds}{\ell}

\newcommand{\rN}{r_N}

\newcommand{\Mpl}{M_{\rm Pl}}
\newcommand{\dd}{\mathrm{d}}

\newcommand{\dS}{\mathrm{dS}}
\newcommand{\half}{\tfrac{1}{2}}

\newcommand{\beq}{\begin{equation}}
\newcommand{\eeq}{\end{equation}}
\newcommand{\bal}{\begin{aligned}}
\newcommand{\eal}{\end{aligned}}
\newcommand{\bc}{\begin{cases}}
\newcommand{\ec}{\end{cases}}

\title{Discharge of near-Nariai black holes}

\author{Lars Aalsma$^a$,}
\author{Puxin Lin$^b$,}
\author{Jan Pieter van der Schaar$^{c}$,}
\author{Gary Shiu$^b$,}

\emailAdd{laalsma@d.umn.edu}
\emailAdd{plin73@wisc.edu}
\emailAdd{j.p.vanderschaar@uva.nl}
\emailAdd{shiu@physics.wisc.edu}

\affiliation{$^a$Department of Physics and Astronomy, University of Minnesota Duluth, Duluth, MN 55812, USA}
\affiliation{$^b$Department of Physics, University of Wisconsin-Madison, 1150 University Avenue, Madison, WI 53706, USA}
\affiliation{$^c$Delta Institute for Theoretical Physics and Institute of Physics, University of Amsterdam, Science Park 904, PO Box 94485, 1090 GL Amsterdam, the Netherlands}

\abstract{We analyze charged particle emission from near-Nariai black holes. We revisit the Festina Lente (FL) bound, a proposed lower bound on the masses of charged particles motivated by the discharge of Reissner-Nordström-de Sitter (RNdS) black holes. We relate the energy and charge carried by the emitted particles to the response of the black hole. In the exact Nariai limit, a stationary state invariant under the combined action of horizon exchange and charge conjugation gives a mean evolution tangent to the Nariai boundary, regardless of the particle mass, under the condition that the evolution of the background is slow as compared to the $\dS_2$ scale. Under the same condition, starting near-Nariai we find that the mean trajectory cannot reach the Nariai boundary for any finite discharge. This result applies even when the emission rate is unsuppressed, as long as the backreaction is under control. The quadratic correction in the near-Nariai expansion determines whether the trajectory approaches or recedes from the boundary. We find that light particles always drive it inward, while above the lukewarm-Nariai intersection sufficiently heavy particles can drive it toward the Nariai boundary, but the Nariai boundary is never reached or crossed. We provide evidence that this behavior persists into the fast discharge regime and that no FL lower bound on the mass is needed to avoid a global crunch. We do not address the ultracold limit, which is out of the scope of our effective field theory analysis.}

\date{\today}

\begin{document}
\maketitle

\section{Introduction}
\label{sec:intro}
A gravitational effective field theory (EFT) with a UV completion is expected to encode information about quantum gravity. Conditions for the consistency of EFTs with quantum gravity often manifest themselves as constraints that ensure regularity of gravitational solutions and their dynamics when coupled to matter fields. Black holes play a special and central role in testing the limits of EFTs due to their strong gravitational and quantum effects. For instance, the generic formation of singularities in general relativity \cite{Penrose:1964wq} led to the weak cosmic censorship conjecture (WCCC) \cite{Penrose:1969pc,Wald:1997wa}, a principle that safeguards the applicability of EFTs outside horizons of macroscopic black holes. In asymptotically flat space, the requirement that extremal charged black holes can discharge motivates the (electric) Weak Gravity Conjecture (WGC) \cite{Arkani-Hamed:2006emk}.

De Sitter (dS) space is another important gravitational system to understand in this respect, due to its direct relevance to our universe and its properties that share similarities with those of black holes. Adding a static, spherically symmetric charged black hole to dS space gives the Reissner-Nordström-de Sitter (RNdS) family, which further enriches the structure of gravitational solutions, allowing for different limits where the gravitational EFT description could potentially break down. These limits are natural testing grounds for quantum gravitational consistency requirements. Notably, \cite{Montero:2019ekk} proposed the Festina Lente bound, conjecturing a lower bound on the masses of charged particles in dS space to forbid singular evolution due to rapid charge emission of RNdS black holes. If true, the FL lower bound, together with the WGC upper bound, could have interesting phenomenological consequences \cite{Montero:2021otb, Abu-Ajamieh:2026koh}. The original analysis in support of this lower bound on the charged spectrum of particles in de Sitter space has some loose ends that are important to resolve. That is what motivates us to perform a detailed analysis of the backreaction of charged decay on RNdS backgrounds and revisit the precise nature of, and evidence for, the FL bound.

In this paper, we therefore revisit charge emission and its effect on the RNdS black hole spacetime. We first study the slow evolution regime, implying that the approximate geometry is RNdS at all times, which includes unsuppressed emission for small enough elementary charges. We then extend the methods and results to cover fast, almost instantaneous, discharge. To circumvent the difficulties of solving complicated time-dependent dynamics involving the Schwinger effect and its gravitational backreaction, we focus on the energetics of the system, keeping track of the initial and final states of the black hole by accounting for the energy flux and electric current associated with the creation of charged particles. In the exact Nariai limit, assuming a stationary state that is invariant under the combined action of horizon exchange and charge conjugation, our approach shows that the Schwinger effect in the probe limit (the details of which we specify) leads to a mean black hole response that is exactly tangent to the Nariai boundary, independent of the mass of the charged particle and the local Schwinger production rate. For near-Nariai solutions, uniformly regular fluxes and controlled mean evolution prevent an initially interior solution from reaching the Nariai boundary during a finite discharge interval. Within this `slow evolution' regime, no lower bound on the mass of the charged particle is required to avoid crossing the Nariai boundary into a globally crunching spacetime. The extension of this approach to the fast evolution regime strongly suggests that, for physically reasonable initial conditions, the final neutral state is regular and within the sharkfin, with the crunching region hidden behind a black hole horizon.  

This article is organized as follows. In Sec.~\ref{sec:RNdS}, we review the RNdS solutions. In Sec.~\ref{sec:fluxes}, we use the conserved energy and charge fluxes to derive tangency in the exact Nariai limit and a conditional no-crossing result for near-Nariai solutions. In Sec.~\ref{sec:DetailedDecay}, we compute the various contributions of the decay channels to the flux ratio and examine how the direction of the slow mean evolution depends on the particle mass and background charge. In Sec.~\ref{sec:fast} we extend the lessons learned from the slow backreaction regime into the fast, almost instantaneous, discharge regime, strongly suggesting that for physically reasonable initial conditions no FL bound is needed to avoid a global crunch.

\section{Charged de Sitter black holes and the Festina Lente bound}
\label{sec:RNdS}
In this section, we review the RNdS solutions and their properties, and give an overview of the arguments that led to the FL bound.
\subsection{Reissner-Nordström-de Sitter solutions}
\begin{figure}
    \centering
    \includegraphics[width=0.65\linewidth]{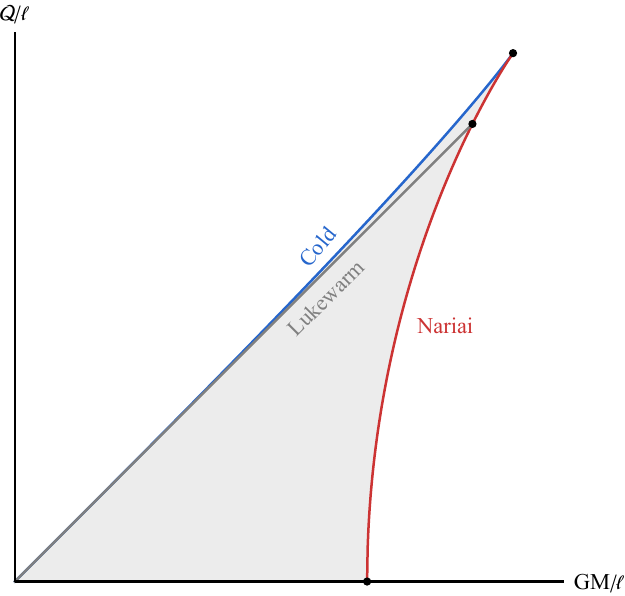}
    \caption{The parameter space of Reissner-Nordström-de Sitter black holes. The cold, Nariai and lukewarm branches satisfy $r_a=r_b$, $r_b=r_c$ and $T_b=T_c$, respectively. The three points on the Nariai line are the neutral Nariai point ($D=1$), the lukewarm-Nariai intersection ($D=\frac{1}{2}$) and the ultracold point ($D=0$).}
    \label{fig:fin}
\end{figure}

The metric describing RNdS black holes is

\beq
ds^2=-f(r)dt^2+\frac{dr^2}{f(r)}+r^2d\Omega^2.
\eeq
Using the conventions of \cite{Aalsma:2025lcb}, the metric function and gauge field are given by
\beq
  f(r) = 1-\frac{r^2}{\lds^2}-\frac{2GM}{r}+\frac{GQ^2}{4\pi r^2}\,,
  \qquad
  A = \Big(-\frac{Q}{4\pi r}+\lambda\Big)\,\dd t\, ,
  \label{eq:metric}
\eeq
The additive constant $\lambda$ fixes the gauge of the stationary potential. For a generic charged RNdS black hole, $f(r)$ has three positive roots $r_a<r_b<r_c$, corresponding to the inner horizon, the
black hole horizon and the cosmological horizon. The region $r_b<r<r_c$ is static. The mass and charge can be expressed in terms of the two outer horizon radii using the rescaled parameters $({\cal M},{\cal Q})$
\beq
\bal
M &= \frac{{\cal M}}{G} = \frac{1}{2G}\frac{r_b^2(r_b^2-\ell^2)-r_c^2(r_c^2-\ell^2)}{(r_c-r_b)\ell^2} ~,\\
Q^2 &= \frac{4\pi {\cal Q}^2}{G} =  \frac{4\pi}{G}\frac{r_c(r_c^2-\ell^2)-r_b(r_b^2-\ell^2)}{(r_c^{-1}-r_b^{-1})\ell^2} ~.
\eal
\eeq
The parameter space of regular black hole solutions $({\cal M},{\cal Q})$ is confined to the
sharkfin region shown in Fig.~\ref{fig:fin}. It is bounded by the cold line $r_a=r_b$, where the black
hole is extremal, and the Nariai line $r_b=r_c$, where the black hole and cosmological horizon coincide. The two boundaries meet at the ultracold point, where $r_a=r_b=r_c$. There is one additional special limit, which is the lukewarm line, at which the two horizons have equal temperature
\cite{Romans}. It emanates from the origin and meets the Nariai line at the lukewarm-Nariai (LN) intersection.

The Nariai solution satisfies $f(\rN)=f'(\rN)=0$, where $r_b=r_c=\rN$. We discuss the near-Nariai expansion in Sec.~\ref{sec:NearNariaiExp}. In terms of the black hole parameters,

\beq \label{eq:NariaiRadiusD}
  \rN^2=\frac{\lds^2}{6}\,(1+D)\,,
  \qquad
  D\equiv\sqrt{1-\frac{12{\cal Q}^2}{\ell^2}}\in[0,1]\,.
\eeq
$D=1$ describes uncharged solutions with $r_N=\ell/\sqrt{3}$ and $D=0$ corresponds to the maximum charge of the ultracold black hole with $r_N=\ell/\sqrt{6}$. The LN intersection corresponds to $r_N=\ell/2$.

Often, it is convenient to describe the dynamics of black hole decay in terms of thermodynamics. Its use lies in the fact that whatever complicated physics governs the decay process, the thermodynamic laws ensure consistency with charge and energy conservation. Formulating the thermodynamic laws of de Sitter black holes is subtle, as the black hole and cosmological horizons generally have different temperatures and there is no asymptotically defined timelike Killing vector. In addition, as discussed in detail in \cite{Aalsma:2025lcb}, defining the thermodynamic first laws with respect to the static observer located between the outer black hole and cosmological horizons requires a different normalization of the timelike Killing vector.

This different (Bousso-Hawking) normalization condition has an especially simple interpretation in the Nariai limit. For a neutral excitation of finite throat energy, the energy defined with respect to the Gibbons-Hawking normalized Killing vector $\xi=\partial_t$ vanishes in the Nariai limit. For a charged excitation the same redshift applies to the energy $\omega-q\Phi_{\cal O}$. We therefore need to rescale the energy to describe the finite energy a near-horizon observer measures in the Nariai limit. This rescaling is equivalent to the change of coordinates performed to see that the near-horizon Nariai geometry is described by two-dimensional de Sitter space times a two-sphere (see Eq. (2.14) of \cite{Aalsma:2025lcb}). This ensures that the temperature defined this way remains finite for charged Nariai black holes (away from the ultracold point) and agrees with the temperature of the near-horizon two-dimensional de Sitter space. Away from the Nariai limit, this choice of normalization expresses the thermodynamic laws of de Sitter black holes with respect to the static observer described by $f'(r_{\cal O})=0$.

Regardless of this subtlety, the ``standard'' thermodynamic first laws can still be useful as long as we take care in understanding that energy is defined with respect to a different frame. In fact, to study the decay of Nariai black holes we find it most convenient to work in Gibbons-Hawking normalization, although we stress that our analysis could also have been performed using Bousso-Hawking normalization. For a fixed background, either normalization gives the same mass balance after converting the energy units and using the same reference for the electrostatic potential. In Gibbons-Hawking normalization the timelike Killing vector is given by $\xi = \partial_t$ and the temperatures of the black hole and cosmological horizons are
\beq
T_{b,c} = \frac{1}{4\pi \ell^2}(r_c-r_b)\left[2+\left(1+\frac{r_{c,b}}{r_{b,c}}\right)^2-\left(\frac{\ell}{r_{b,c}}\right)^2\right] ~.
\eeq
We see that in this normalization, both temperatures vanish in the Nariai limit. The first laws of the two horizons are given by
\cite{GibbonsHawking, Dolan}
\beq
\delta M=T_b\,\delta S_b+\Phi_b\,\delta Q,\qquad
\delta M=-T_c\,\delta S_c+\Phi_c\,\delta Q,
\label{eq:firstlaws}
\eeq
with $\Phi_{b,c}=\Phi(r_{b,c})-\Phi(r_\infty)$ the potential difference between each horizon and the formal $r\to\infty$ reference, with $\Phi(r_\infty)=0$ when $\lambda=0$. Infinity lies outside the static patch. The difference is invariant under a constant shift of the electrostatic potential. Here $\Phi(r)=-\xi^\mu A_\mu$ and $S_{b,c}$ are the entropies of the horizons. The second equation can be read as the first law of an ensemble of energy $-M$ and charge $-Q$. In electrovacuum, Gauss's law on the region between the two horizons gives $Q_c=-Q_b$ with the respective outward orientations. The opposite energy assignment follows from the sign of the cosmological-horizon first law. This gives the natural interpretation of the cosmological horizon as a thermal system with opposite charges from the black hole \cite{Aalsma:2025lcb}. The total entropy of the combined system is the sum of the entropies of the two horizons, which is maximal for the empty de Sitter solution, suggesting that black hole states in de Sitter space correspond to excited, lower entropy states whose likelihood is exponentially suppressed by the entropy difference \cite{Morvan:2022ybp, Morvan:2022aon}. More specifically, at fixed charge below the LN intersection, the Nariai solution is the maximal-mass state and a local minimum of the total entropy along the fixed-charge family. In this case, the black hole and cosmological horizons are in an unstable equilibrium where Hawking radiation evolves the system towards the stable lukewarm state. For fixed charge backgrounds above the LN intersection, the cosmological temperature instead exceeds the black hole temperature, implying that the Nariai state is a local entropy maximum. 

As we will soon discover, the leading mean response at exact Nariai is tangent to the Nariai line for the natural symmetric state we will consider. The slope of the Nariai line follows from the first laws \eqref{eq:firstlaws},

\beq \label{eq:nariaislope}
T_b=T_c =0: \qquad \frac{dM_N}{dQ} = \Phi_N ~,
\eeq
where
\beq
\Phi_N = \frac{Q}{4\pi r_N} = \sqrt{1-D}\Mpl \qquad (Q\geq 0) ~.
\eeq
Here we defined the reduced Planck mass $\Mpl^{-2}=8\pi G$. As we will see, a straightforward analysis of charged decay in the exact Nariai limit will coincide with this slope of the Nariai boundary. 

\subsection{Black hole decay and the Festina Lente bound}
One particularly interesting application of black hole thermodynamics is to understand what processes, if any, can cause a black hole to leave its phase space of regular solutions and potentially leave behind a naked singularity. Such processes seem pathological as they are in conflict with the Weak Cosmic Censorship Conjecture (WCCC). Using the Iyer-Wald formalism, Sorce and Wald \cite{SorceWald} showed that matter obeying the null energy condition cannot overcharge or overspin a nearly extremal Kerr-Newman black hole through second order in their perturbative analysis, assuming linear stability and late-time settling. If it is not possible to form a naked singularity by adding matter to the black hole, it seems likely that the spontaneous discharge of a black hole respects similar constraints. This is indeed thought to be the case for asymptotically flat black holes.

The situation in de Sitter space, however, is potentially more subtle. For black holes sufficiently close to the Nariai limit, the cosmological repulsion can assist in extracting (charged) particles from the black hole. For charged particles that are sufficiently light, one might therefore expect a catastrophic decay process in which a near-Nariai black hole discharges very rapidly without losing a large amount of mass. If so, this presents the danger that the black hole will exits the sharkfin space of regular black hole solutions in de Sitter space.

In \cite{Montero:2019ekk}, the authors studied the decay of charged Nariai black holes and showed that suppression of Schwinger production in the locally flat approximation requires $m^2\gtrsim |qE|$. Evaluating this scale at the largest allowed electric field, corresponding to the ultracold Nariai limit, gives $|qE|\sim |q|\Mpl/\ell$. They argued that as long as this constraint is satisfied, the quasi-static evolution of (near-)Nariai black holes never leaves the sharkfin.\footnote{In that regime, \cite{Montero:2019ekk} used an effective semi-classical analysis of the energy and charge currents and concluded that the quasi-static evolution of (near-)Nariai black holes follows a trajectory tangent to the Nariai boundary regardless of the mass of the charged particle: a result we recover from thermodynamics, charge and energy conservation, and the natural symmetry of the state.} If instead the mass is below the bound, the decay is unsuppressed and, according to \cite{Montero:2019ekk}, leads to an instantaneous discharge of the Nariai black hole state that converts the energy of the electric field into radiation, causing the spacetime to crunch into a singularity in finite time. Furthermore, their claim is that the mass of the resulting geometry exceeds that of a neutral Nariai black hole. If so, the natural interpretation would be to assume that the original Nariai solution evolved into a globally crunching spacetime crossing the Nariai boundary. 

Instead, we will argue that unsuppressed emission does not cause the black hole to leave the sharkfin. This would be consistent with other examples and partial results where charged black holes can lose charge rapidly due to unsuppressed superradiance, without developing a naked (globally crunching) singularity \cite{Aalsma:2023mkz}.\footnote{However, in that paper it was not established that this superradiant process is the dominant decay channel.}

A key realization that supports the idea of unsuppressed charged decay not resulting in globally singular backgrounds is that an emitted charged particle takes away a minimal amount of energy through the electrostatic contribution to its canonical energy. As we will clarify, in the quasi-static limit this causes the decay trajectory of exact Nariai black holes to be exactly tangent to the Nariai boundary, regardless of the mass of the particle, as was also observed in \cite{Montero:2019ekk}, but not explained. Our main claim is that, even in the unsuppressed regime where the decay is mediated by many charge carriers, regular mean energy and charge fluxes prevent crossing of the Nariai boundary under the conditions detailed below. We will explain how this differs from the instantaneous and exactly homogeneous discharge model of \cite{Montero:2019ekk}.

In support of this claim, we re-analyze the discharge of (near-)Nariai black holes by tracking the expectation values of energy flux and electric current. In the exact Nariai limit, horizon exchange combined with charge conjugation fixes the energy flux in a stationary state. The magnitude of the charge flux remains state dependent. As a result, for a quantum state respecting the symmetries of the Nariai background the decay is tangent to the Nariai boundary, even in the unsuppressed limit, as long as the backreaction is under control and the evolution is correspondingly slow as compared to the $\dS_2$ scale. Analyzing the decay of near-Nariai black holes requires more care since the background no longer carries this symmetry. However, we demonstrate that for a smooth family of states the leading correction to the energy-to-charge flux ratio appears at second order in the near-Nariai expansion parameter. We then extend these methods and lessons to the fast, almost instantaneous, discharge regime, providing evidence that a global crunch can be understood as a result of initial conditions that are assumed to be exactly homogeneous (in the Nariai limit) and the crunching region is typically, for physically reasonable, initial conditions hidden behind a black hole horizon. 

We use this observation to establish two results:

\begin{enumerate}
\item \textbf{Near-Nariai black holes cannot cross the Nariai boundary.} We define the mass gap $\mathcal G=M_N(Q)-M$ as the difference between the Nariai mass at charge $Q$ and the black hole mass $M$. Assuming that the fluxes admit a uniform expansion around the symmetric Nariai limit with a nonzero, but limited, charge flux, and that backreaction remains under control\footnote{We require the charge, electric field, and geometry to change sufficiently slowly over the transport time that the fluxes can be evaluated on an instantaneous RNdS background. This still allows the decay probability to be unsuppressed, see Eq. \eqref{eq:small_back}.}, we find that $d\mathcal G/d\mathcal S=\mathcal G \, \mathcal B$, where $\mathcal S=Q_0-Q$ is the charge lost. If $\mathcal B$ is uniformly bounded from below on the finite discharge interval, then $\mathcal G(\mathcal S)>0$ for an initially positive gap. Thus, even when the mean trajectory points toward the Nariai boundary, it cannot reach that boundary. This conclusion requires no microscopic model for the decay, it only relies on slow evolution of the background geometry.

\item \textbf{Light particles move near-Nariai black holes inward.} In the particle-emission model of Sec.~\ref{sec:DetailedDecay}, we show that the charged decay of near-Nariai black holes always points inwards when the charge-to-mass ratio of the particles mediating the decay is sufficiently large. In the massless limit, the energy-to-charge flux ratio, through quadratic order, is independent of the overall decay rate. The resulting evolution always points towards the interior of the sharkfin. Upon extending the analysis beyond the slow evolution regime we provide evidence that for physically reasonable initial conditions the fast discharge of a near-Nariai state ends up in a neutral black hole state, with the crunching region contained within a black hole horizon.  
\end{enumerate}

Our assumption that the near-Nariai fluxes are smoothly connected to the symmetric result in the exact Nariai limit has a neutral precedent. For neutral near-Nariai black holes, \cite{Shi:2026wnk} showed that the state prepared by the no-boundary prescription reproduces the leading late-time Hawking flux obtained by imposing regularity at both horizons. This flux vanishes at exact Nariai and develops smoothly as the horizons separate. We assume an analogous regular dependence of the mean energy and charge fluxes for the charged state considered in this work. Our analysis applies away from the ultracold point, where the near-Nariai expansion is no longer converging and we enter a strong coupling regime.

\section{Charge and energy flux in the (near-)Nariai limit} \label{sec:fluxes}
We first define the conserved charge and energy fluxes carried by the fields that mediate the decay of a (near-)Nariai black hole. Relating these fluxes to the mass and charge parameters allows us to study the decay under assumptions about the quantum state. In the exact Nariai limit, horizon-exchange symmetry combined with charge conjugation makes the leading mean evolution tangent to the Nariai line. For a sufficiently smooth continuation of the state, the first possible correction to the flux ratio is quadratic in the near-Nariai expansion parameter. Its sign determines whether the gap to the Nariai boundary grows or shrinks. We will show that an initially positive gap stays positive over any finite discharge interval on which the bounds below hold.\footnote{In Sec.~\ref{sec:DetailedDecay} we study a specific model of charged decay and compute its second-order correction in the Nariai expansion.}

As we show in App.~\ref{app:ChargeMassEvo}, in the quasi-static regime the mass and charge parameters evolve according to the fluxes of the canonical energy current and the electric current,

\beq
J^\mu = -{\cal T}^\mu_{\,\,\,\nu}\xi^\nu +\Phi j^\mu ~, \qquad j^\mu = \nabla_\nu F^{\mu\nu} ~.
\eeq
Here $j^\mu=\langle\hat j^\mu\rangle$ and ${\cal T}_{\mu\nu}=\langle\hat{\cal T}_{\mu\nu}\rangle$ are the electric current and matter stress tensor of the fields mediating the decay. Maxwell's equation relates the mean current to the electromagnetic response of the perturbed solution. To leading order we evaluate the fluxes on the instantaneous RNdS background. In a stationary gauge, the Lorentz force equation $\nabla_\mu {\cal T}^\mu{}_{\nu}=F_{\nu\rho}j^\rho$, charge conservation, and $\xi^\nu F_{\nu\rho}=\partial_\rho\Phi$ imply $\nabla_\mu J^\mu=0$. For a spherically symmetric state, the outward fluxes per unit static time $t$ are
\beq
{\cal F}_Q =4\pi r^2j^r ~, \quad {\cal F}_E =4\pi r^2J^r ~.
\eeq
During discharge, the black hole mass and charge parameters evolve as
\beq
\frac{d\langle M\rangle}{dt} = -{\cal F}_E ~, \qquad \frac{d\langle Q\rangle}{dt} = -{\cal F}_Q ~.
\eeq
In order for this identification to hold, backreaction must be under control such that we can use a (near-)RNdS solution. We require in particular that the black hole charge $Q$ and the redshift at the static sphere, $\epsilon=\sqrt{f(r_{\cal O})}$, change by only a small fraction,
\beq \label{eq:small_back}
    \ell_2\frac{|\tilde {\cal F}_Q|}{|Q|}\ll 1 ~,
    \qquad
    \frac{|\Delta\epsilon|}{\epsilon}\ll 1 ~,
\eeq
where $\tilde {\cal F}_Q=-dQ/d\tau$ and $\Delta\epsilon$ is the change in $\epsilon$ over one transport time. These conditions allow for unsuppressed particle production provided that the cumulative backreaction over this time remains small. Before studying the fluxes in more detail, we first introduce the expansion used to take the Nariai limit.

\subsection{Near-Nariai expansion} \label{sec:NearNariaiExp}
Let $r_{\cal O}$ be the radius of the static sphere where a neutral particle can remain at rest between the black hole and cosmological horizons. It obeys $f'(r_{\cal O})=0$. We define the expansion parameter

\beq \label{eq:expand}
\epsilon^2\equiv f(r_{\cal O}) ~,
\eeq
which is small in the near-Nariai regime. We take $\epsilon\to0$ at fixed charge, away from the ultracold endpoint. The near-horizon geometry then becomes two-dimensional de Sitter space with radius

\beq
\ell_2^{-2}\equiv\lim_{\epsilon\to 0}\left(-\half f''(r_{\cal O})\right) ~,
\eeq
times a two-sphere with radius $r_N$. The following relations hold
\beq
\frac{6}{\ell^2}=\frac{1}{\ell_2^2}+\frac{1}{r_N^2} ~,\qquad
\frac{\ell_2}{r_N}=\frac{1}{\sqrt D}\ge1 ~,\qquad
r_{\cal O}=r_N\Big(1-\frac{\epsilon^2}{2D}+\dots\Big)<r_N ~,
\label{eq:rO}
\eeq
where $D$ is the charge parameter defined in \eqref{eq:NariaiRadiusD}. The first relation connects the radii of $\dS_4$, $\dS_2$, and $S^2$. The second shows that $\ell_2\ge r_N$, with a parametric hierarchy as $D\to0$. The third shows that, at the same charge, the near-Nariai static sphere lies at a smaller radius than its exact Nariai counterpart.

To resolve the near-horizon $\dS_2$ region, we use Bousso-Hawking normalization (see \cite{Aalsma:2025lcb}) and introduce the coordinates
\beq
\tau = \epsilon t ~, \qquad \rho = \frac{r-r_{\cal O}}{\epsilon} ~.
\eeq
The metric then becomes
\beq
ds^2 = -\hat f(r)d\tau^2 + \hat f(r)^{-1}d\rho^2 + r^2d\Omega_2^2 ~,
\eeq
where $\hat f(r)=f(r)/\epsilon^2$. Introducing $u=\rho/\ell_2$ and expanding at fixed $u$ gives
\beq
\hat f = 1-u^2+k\epsilon u^3+{\cal O}(\epsilon^2) ~,
\eeq
where
\beq \label{eq:kdef}
k = \frac{f_N'''(r_N)\ell_2^3}{6} = \frac{2(2D-1)}{3D^{3/2}} ~.
\eeq
Here $f_N$ is the blackening function of the limiting Nariai solution. At $\epsilon=0$ the geometry is $\dS_2\times S^2$, with the two horizons at $u=\pm1$ related by $u\to-u$. The coefficient $k$ controls the first-order asymmetry of $\hat f$. It vanishes at the LN point, is positive on the low-charge branch and negative on the high-charge branch, and diverges as the ultracold endpoint is approached. The horizons sit at $u_{b,c}=\mp1+\tfrac{k}{2}\epsilon+{\cal O}(\epsilon^2)$, with temperatures
\beq
\tilde T_{b,c}=\frac{1}{2\pi\ell_2}\bigl(1\pm k\epsilon+{\cal O}(\epsilon^2)\bigr) ~,\qquad
T_{b,c}=\epsilon\,\tilde T_{b,c} ~.
\label{eq:temps}
\eeq
The tildes denote Bousso-Hawking normalization. The Gibbons-Hawking temperatures vanish as $\epsilon\to0$. The black hole horizon is hotter than the cosmological horizon on the low-charge branch and colder on the high-charge branch. At LN their temperatures agree through this order.

Finally, the electric potential varies across the throat as
\beq
\Phi(r)=\Phi_{\cal O}+\ell_2 u\Phi_{\cal O}'\epsilon+\frac12\ell_2^2u^2\Phi_{\cal O}''\epsilon^2 + \dots ~.
\label{eq:Phi}
\eeq
So, the electric field is
\beq
E(u) = -\Phi'(r) = E_{\cal O}\left(1-\frac{2\epsilon\ell_2u}{r_{\cal O}}\right) + \dots ~,
\eeq
where $\Phi_{\cal O}=\Phi(r_{\cal O})$ and $E_{\cal O}=E(r_{\cal O})$. The field magnitude is larger on the black hole side because $|E|\propto r^{-2}$.

We will now use these expansions to determine the fluxes in the exact Nariai and near-Nariai limits.

\subsection{Flux in the exact Nariai limit}
In the Nariai throat the outward fluxes through a surface of constant $u$ per unit time $\tau$ are

\beq
\bal
{\cal F}_Q(u) &= 4\pi r_N^2 \ell_2 j^u(u) ~, \\
{\cal F}_E(u) &= 4\pi r_N^2 \ell_2 J^u(u) ~.
\eal
\eeq
Here we retain Gibbons-Hawking energy normalization, $\xi=\partial_t=\epsilon\partial_\tau$, and use the same throat time $\tau$ for both fluxes. On each fixed background a flux per unit $t$ equals $\epsilon$ times the corresponding flux per unit $\tau$, so their ratio is independent of this choice of clock.

Conservation and stationarity of the state on each fixed background imply that both fluxes are independent of $u$. In the exact Nariai limit, we assume that the quantum state is invariant under horizon exchange $u\to-u$ combined with charge conjugation $q\to-q$.\footnote{For the role of the quantum state in the decay of neutral Nariai black holes, see \cite{Shi:2026wnk}.} To apply this symmetry, first center the potential at the static sphere and express the energy in throat units,
\beq \label{eq:odd_current}
\frac{J^u-\Phi_{\cal O} j^u}{\epsilon}
= -{\cal T}^u{}_{\tau}
+\frac{\Phi(u)-\Phi_{\cal O}}{\epsilon}\,j^u ~.
\eeq
The limiting potential difference $(\Phi(u)-\Phi_{\cal O})/\epsilon\to-\ell_2 E_N u$ is odd. In the limiting state ${\cal T}^u{}_{\tau}$ is odd because the radial index changes sign under reflection. For $j^u$, charge conjugation supplies a second minus sign, so $j^u$ is even. So, in total \eqref{eq:odd_current} is odd in the limit $\epsilon\to 0$. The flux associated with this current is independent of $u$ and must vanish. Thus, to leading order,
\beq \label{eq:FluxRelaExactNariai}
{\cal F}_E=\Phi_{\cal O}{\cal F}_Q ~.
\eeq
For a nonzero limiting charge flux, the ratio is therefore
\beq
\lim_{\epsilon\to0}
\frac{{\cal F}_E}{{\cal F}_Q}
=\Phi_N ~,
\eeq
where $r_{\cal O}\to r_N$ at the same charge. The mean mass and charge changes thus obey
\beq
\frac{d\langle M\rangle}{d\langle Q\rangle} = \Phi_N ~.
\eeq
This is the slope of the Nariai line in \eqref{eq:nariaislope}. As explained before, the balance laws in App.~\ref{app:ChargeMassEvo} require the backreaction over a transport time to be small enough for the instantaneous RNdS geometry to remain a good approximation. This condition can also hold for an unsuppressed decay rate.

Consequently, the leading mean backreaction about exact Nariai is tangent to the Nariai boundary. Next, we will parametrize the leading corrections to this result in the near-Nariai limit.

\subsection{Flux in the near-Nariai limit} \label{sec:FluxNearNariai}
We now parametrize the energy and charge fluxes ${\cal F}_E$ and ${\cal F}_Q$ in the near-Nariai limit. We start with a black hole whose mass differs from the Nariai mass $M_N$ at the same charge by
\beq
{\cal G}(M,Q)=M_N(Q)-M ~,
\eeq
which is positive in the interior and vanishes on the Nariai boundary. We study the evolution of $\mathcal G$ for an initially interior solution during net discharge.

At the static sphere, the canonical energy current expressed in near-horizon coordinates gives
\beq
{\cal F}_E-\Phi_{\cal O}{\cal F}_Q
=-4\pi r_{\cal O}^2\ell_2\epsilon\,
{\cal T}^u_{\,\,\,\tau}(0) ~.
\eeq
The symmetry of the limiting state gives ${\cal T}^u{}_{\tau}(0)=0$ at $\epsilon=0$. Assuming a uniformly smooth continuation of the state in the regular throat coordinates, we can therefore expand

\beq
\bal
{\cal F}_E-\Phi_{\cal O}{\cal F}_Q
&=\epsilon^2{\cal A}(Q)+{\cal O}(\epsilon^3) ~, \\
{\cal F}_Q
&={\cal F}_Q^{(0)}(Q)+{\cal O}(\epsilon) ~,
\eal
\eeq
where ${\cal A}$ is determined by the state. We assume that ${\cal F}_Q^{(0)}$ is bounded away from zero on the compact charge interval considered and that the remainders are uniform there. The ratio is then
\beq
\frac{{\cal F}_E}{{\cal F}_Q}
=\Phi_{\cal O}
+\epsilon^2\frac{{\cal A}(Q)}{{\cal F}_Q^{(0)}(Q)}
+{\cal O}(\epsilon^3) ~,
\eeq
so the first possible correction to the Nariai flux ratio is quadratic in $\epsilon$.

To relate this correction to the gap, compare a near-Nariai solution with the Nariai solution at the same charge. Then
\beq
f(r)=f_N(r)+\frac{2G{\cal G}}{r} ~,
\eeq
where $f_N(r_N)=f_N'(r_N)=0$. Since $r_{\cal O}-r_N={\cal O}(\epsilon^2)$, evaluating this equation at $r_{\cal O}$ gives
\beq
{\cal G}=\frac{r_N}{2G}\epsilon^2+{\cal O}(\epsilon^4) ~.
\eeq
We can therefore relate the distance ${\cal G}$ from the Nariai limit to the fluxes as
\beq \label{eq:near-NariaiFlux}
\frac{{\cal F}_E}{{\cal F}_Q}
=\Phi_{\cal O}
+{\cal G}\frac{2G}{r_N}
\frac{{\cal A}(Q)}{{\cal F}_Q^{(0)}(Q)}
+{\cal O}({\cal G}^{3/2}) ~.
\eeq

Denote the charge lost by ${\cal S}=Q_0-Q$, so that $d{\cal S}/d\tau={\cal F}_Q>0$. Using $M_N'(Q)=\Phi_N$ gives

\beq
\bal
\frac{d{\cal G}}{d{\cal S}}
&=\frac{{\cal F}_E}{{\cal F}_Q}-\Phi_N \\
&=(\Phi_{\cal O}-\Phi_N)
+{\cal G}\frac{2G}{r_N}
\frac{{\cal A}(Q)}{{\cal F}_Q^{(0)}(Q)}
+{\cal O}({\cal G}^{3/2}) ~.
\eal
\eeq
At fixed charge, \eqref{eq:rO} gives $\Phi_{\cal O}-\Phi_N=\Phi_N\epsilon^2/(2D)+{\cal O}(\epsilon^4)$. This geometric shift contributes at the same order as the state-dependent term. Combining both contributions and their remainders into ${\cal B}$ gives

\beq \label{eq:Beqn}
\frac{d{\cal G}}{d{\cal S}}
={\cal G}{\cal B}(Q,{\cal G}) ~.
\eeq
Assume that ${\cal B}(Q,{\cal G})\geq-C$ for some finite $C\geq0$, uniformly on the charge interval and for all sufficiently small positive gaps. For an initially positive gap, integration of $d\log{\cal G}/d{\cal S}\geq-C$ then gives

\beq
{\cal G}({\cal S})
\geq{\cal G}(0)e^{-C{\cal S}}>0 ~.
\eeq
Thus an initially interior mean trajectory cannot reach the Nariai boundary over a finite discharge interval while these bounds and the quasi-static approximation hold. This statement allows either sign of the near-Nariai correction.

Next, we study a specific decay model to evaluate the second-order correction and determine the direction of the mean evolution.

\section{Decay of near-Nariai black holes} \label{sec:DetailedDecay}
In Sec.~\ref{sec:fluxes} we found that the leading mean response at exact Nariai is tangent to the Nariai line. For the smooth family of states considered there, the ratio of energy flux to charge flux first departs from $\Phi_{\mathcal O}$ at second order in $\epsilon$. Here we compute that correction using a charged particle model on a fixed near-Nariai background. We show how the first-order correction in $\epsilon$ to the charge-to-energy flux ratio averages to zero over a continuous family of emission processes, identify three contributions to the quadratic correction, and determine when their sum drives the black hole toward the interior of the sharkfin. The resulting flux ratio is given in \eqref{eq:QuadraticFluxes}. We treat the emitted charges as probes.

\subsection{Mass and charge transported by particles}
Previously, we showed how the conserved charge and energy currents lead to fluxes that can be related to the black hole mass and charge parameters. Here, we will assume that the decay is mediated by particles. The canonical energy of a particle with rest mass $m$ and charge $q$ is given by
\beq
\omega = -(m u_\mu +qA_\mu)\xi^\mu ~.
\eeq
As before, we use Gibbons-Hawking normalization $\xi=\partial_t$ and define the electric potential with respect to infinity. A particle at rest at radius $r=R$ obeys
\beq \label{eq:particle_energy}
\text{At rest:} \qquad \omega = m\sqrt{f(R)}+q\Phi(R) ~.
\eeq
As explained in App. \ref{app:ChargeMassEvo}, at probe order the emission of such a particle by the black hole changes the black hole mass and charge parameters as

\beq\label{eq:deltas}
\delta Q=-q ~,\qquad \delta M=-\omega ~.
\eeq
We consider three discharge processes, taking $Q>0$ and $q>0$. First, the black hole horizon emits a particle of charge $q$ and energy $\omega_{+q}$. Treating the particle as a shell, the region between the black hole horizon and the shell has parameters $(M-\omega_{+q},Q-q)$. These characterize the whole static region once the shell leaves through the cosmological horizon. Second, if a shell of charge $-q$ and energy $\omega_{-q}$ is emitted from the cosmological horizon, the region outside it has parameters $(M+\omega_{-q},Q-q)$. This determines the complete static region once the shell falls into the black hole. Third, instead of emission of charge from one of the horizons, consider the creation of a pair of particles in the static region. Suppose a negative charge shell appears at $R_2$ and a positive charge shell at $R_1>R_2$. For a pair created from the vacuum with the same initial parameters on both sides of the pair, matching the interior of $R_2$ to the exterior of $R_1$ implies
\beq\label{eq:pair_energy_balance}
\omega_{+q}+\omega_{-q}=0 ~,
\eeq
while the region between the shells has parameters $(M-\omega_{+q},Q-q)$. For $m>0$ the two particles cannot both be created at rest at the same radius inside the static patch, where their Killing energies would sum to $2m\sqrt{f(R)}>0$. Below we identify their initial positions with the endpoints of a classically forbidden interval.

All three cases are summarized by a single rule. A discharge event transfers a charge $+q$ from the black hole side to the cosmological side at some Killing energy $\omega$, with $\omega=\omega_{+q}$ for an emitted positive charge and $\omega=-\omega_{-q}$ for an absorbed negative charge. This assumes that the emitted quanta reach the horizons without further interaction, so that each event is characterized by a conserved energy.

For radial motion, the rest energy of a particle of charge $\pm q$ defines the potential
\beq
V_\pm(r) =  m\sqrt{f(r)}\pm q\Phi(r) ~,
\eeq
which follows from \eqref{eq:particle_energy}. For charge $+q$, the canonical radial momentum $p_r$ satisfies
\beq
p_r^2 = \frac{(\omega-q\Phi(r))^2}{f(r)^2}-\frac{m^2}{f(r)} ~.
\eeq
Classically, a particle can propagate where $p_r^2\geq 0$, which requires
\beq\label{eq:gap}
\omega\geq V_+(r)\qquad\text{or}\qquad\omega\leq-V_-(r) ~.
\eeq
Between the two branches, $|\omega-q\Phi(r)|<m\sqrt{f(r)}$ and radial propagation is classically forbidden.

\begin{figure}
    \centering
    \includegraphics[width=1\linewidth]{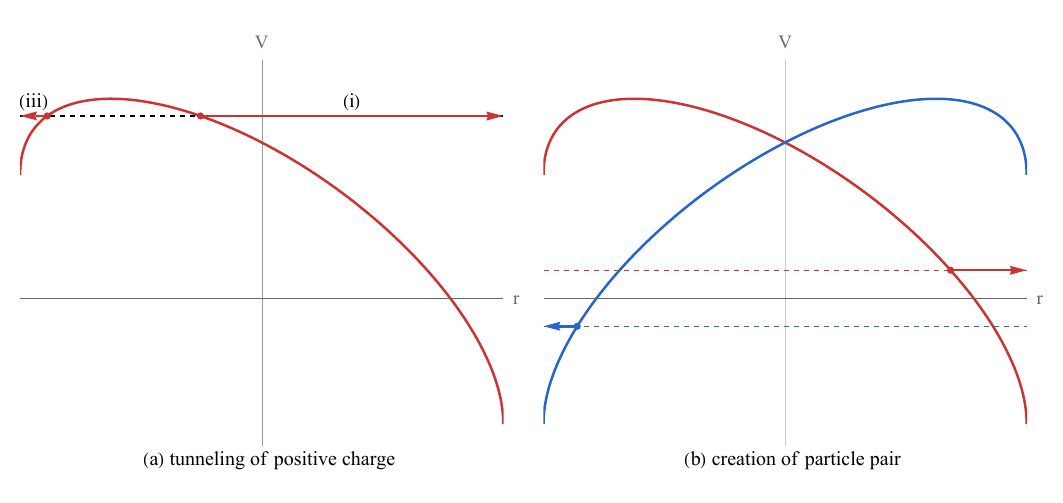}
    \caption{Effective potentials and production channels. (a) The potential for a positive charge. The red arrows show the outward and inward trajectories associated with horizon emission channels (i) and (iii) in Tab.~\ref{tab:decay_channels}, where channel (iii) corresponds to an up-charge that is entropically suppressed and can be ignored. (b) Potentials for positive (red) and negative (blue) charges, plotted against each particle's own energy. The arrows show the Lorentzian trajectories after the pair has been created, satisfying $\omega_{+q}+\omega_{-q}=0$, see App.~\ref{app:instanton}.}
    \label{fig:tunneling}
\end{figure}

Where $\omega\geq V_+$, the mode describes a positive charge of energy $\omega$. Where $\omega\leq-V_-$, it describes a negative charge of energy $-\omega$. These potentials meet at the horizons. At fixed $r$ their separation is $2m\sqrt{f(r)}$, the width of the classically forbidden band. Fig.~\ref{fig:tunneling} illustrates the trajectories of the discharge processes that we will consider.

A charged particle can appear with vanishing radial momentum where its Killing energy intersects the potential. It can remain at rest only at an extremum. A positive charge at the maximum of $V_+$ can be emitted by the black hole through thermal activation alone, with its partner behind the black hole horizon. Likewise, a negative charge at the maximum of $V_-$ can be emitted by the cosmological horizon through thermal activation. These processes admit a static worldline instanton description, see App.~\ref{app:instanton}. At intermediate transfer energies a classically forbidden interval separates the turning points, and thermal activation has to be accompanied by quantummechanical tunneling through the barrier, for $\omega>q\Phi_b$ or $\omega<q\Phi_c$. For lower transfer energies $q\Phi_c<\omega<q\Phi_b$ it corresponds to a pair creation process, separating a particle and anti-particle branch in the static patch region.

\subsection{Potentials and instantons in the near-Nariai limit}
Using the set-up of Sec.~\ref{sec:NearNariaiExp}, we expand the potentials at fixed $|u|<1$ as
\beq
\pm V_\pm(u)=q\Phi_{\mathcal O}+\epsilon\left(\pm m\sqrt{1-u^2}-qE_{\mathcal O}\ell_2 u\right)
+\epsilon^2\left(\pm\frac{kmu^3}{2\sqrt{1-u^2}}+\frac{qE_{\mathcal O}\ell_2^2}{r_{\mathcal O}} u^2\right)+{\cal O}(\epsilon^3) ~.
\eeq
To locate the critical points, we define
\beq
m_{\star} \equiv \sqrt{m^2 + q^2 E_{\cal O}^2\ell_2^2} ~, \qquad y \equiv \frac{q E_{\cal O}\ell_2}{m_\star} ~.
\eeq
For $m>0$, extremizing the order-$\epsilon$ potentials gives
\beq
\pm V_\pm'(u) = 0 \quad \Rightarrow \quad u = \mp y+{\cal O}(\epsilon) ~.
\eeq

The order-$\epsilon$ shift of each critical point contributes to its energy only at order $\epsilon^3$, since the leading potential is stationary there. For a particle of charge $\pm q$ we obtain
\beq
\omega_\pm = \pm \bar \omega + \epsilon m_\star+{\cal O}(\epsilon^3) ~, \qquad \bar\omega \equiv q\Phi_{\cal O}+\epsilon^2\omega^{(2)} ~.
\eeq
The explicit expression for the second-order correction to the energy is
\beq
\omega^{(2)} \equiv qE_{\cal O}\ell_2 y^2\left(\frac{\ell_2}{r_{\cal O}}-\frac k2\right) = q\Phi_N y^2\frac{(D+1)}{3D^2}+{\cal O}(\epsilon^2) ~.
\eeq
This positive coefficient shifts the center of the transfer-energy window. Its width through quadratic order is
\beq
\omega_{\rm gap} = \omega_++\omega_- = 2\epsilon m_\star+{\cal O}(\epsilon^3) ~.
\eeq
The window shrinks in Gibbons-Hawking energy because $\partial_t=\epsilon\partial_\tau$. Its width in the regular throat energy is $\omega_{\rm gap}/\epsilon\to2m_\star$.

We restrict the calculation to the transfer-energy window $-\omega_-\leq\omega\leq\omega_+$, as energies outside of this window are further Boltzmann suppressed. To the order retained, these energies can be parametrized as
\beq \label{eq:energy_para}
\omega = \bar\omega + \epsilon m_\star x ~, \quad x\in[-1,1] ~.
\eeq
At leading order, the two radial turning points are
\beq
u_{L,R} = -xy \mp \sqrt{(1-x^2)(1-y^2)} ~.
\eeq
At $x=\pm1$ the turning points coalesce at an extremum. At $x=+y$ the left turning point reaches the black hole horizon, and at $x=-y$ the right turning point reaches the cosmological horizon. These leading-order thresholds separate three regimes.

\begin{enumerate}
\item $y<x\leq1$: A positive charge of energy $\omega>q\Phi_b$ emerges from the black hole horizon, with its partner behind the black hole horizon, enforcing charge conservation. At $x=1$ it arrives on top of the barrier of $V_+$ with vanishing momentum. This is the thermally assisted instanton channel (i), which we have listed in Tab. \ref{tab:decay_channels}. For $y<x<1$ the single particle has to tunnel through the potential barrier, between the two points at $u_L$ and $u_R$. 

\item $-1\leq x<-y$: A negative charge of energy $-\omega>-q\Phi_c$ emerges from the cosmological horizon and falls into the black hole. Its positively charged partner remains beyond the cosmological horizon. At $x=-1$ it reaches the maximum of $V_-$ at rest, corresponding to the thermally assisted instanton channel (ii) in Tab.~\ref{tab:decay_channels}. For $y>x>-1$ it tunnels through the barrier.

\item $|x|<y$: The transfer energy $\omega$ intersects $-V_-$ at $u_L$ and $V_+$ at $u_R$. In this case a pair of particles is created between the horizons, with the negative charge at $u_L$ and the positive charge at $u_R$, adding to the positive charge current flowing out of the black hole. Again, an analogous negative charge current flowing into the black hole is also there, but entropically suppressed and can be safely ignored. The particles in the pair satisfy $\omega_{+q}+\omega_{-q}=0$. The negative charge falls into the black hole and the positive charge is expelled through the cosmological horizon.
\end{enumerate}
In Fig.~\ref{fig:dS2_instantons} of App.~\ref{app:instanton} we plotted the representative instantons for the different processes (positive charge black hole horizon emission, negative charge cosmological horizon emission and pair creation with preferred positive charge orientation).

As a warm-up we first consider particles created at rest at the critical points of the potential. These events are described by static worldline instantons: closed Euclidean trajectories whose actions determine the leading semiclassical exponents \cite{Massar:1997ic,DunneSchubert,Lin:2024jug}. We will summarize the most important points, for all the details we refer to App.~\ref{app:instanton} for details.

\subsubsection*{Charged particle production at the critical points}
In the Nariai limit, the Euclidean geometry is $S^2\times S^2$ \cite{MannRoss}. We call the sphere of radius $r_N$ the transverse sphere and the one of radius $\ell_2$ the Euclidean continuation of $\mathrm{dS}_2$. Spherical symmetry permits a decomposition in angular momentum on the transverse sphere. We first analyze the radial, $s$-wave saddle and include higher angular modes in App.~\ref{app:one_loop}.

In the exact Nariai limit the poles of the Euclidean $\mathrm{dS}_2$ sphere correspond to the two horizons. The continued electric field is proportional to its area form, with flux of magnitude $4\pi |E_N|\ell_2^2$. The Euclidean time period is $\tilde\beta=2\pi\ell_2$, the inverse temperature measured by static observers in the Lorentzian $\dS_2$ geometry\footnote{The tilde denotes Bousso-Hawking normalization \cite{Aalsma:2025lcb}. The Gibbons-Hawking temperature tends to zero in the Nariai limit.}. Near Nariai, regularity at each horizon fixes its Euclidean period. With $k$ defined in \eqref{eq:kdef}, these periods are
\beq
\tilde \beta_\pm=2\pi\ell_2\bigl(1\pm k\epsilon+{\cal O}(\epsilon^2)\bigr) ~,
\label{eq:betas}
\eeq
where the upper sign denotes the cosmological horizon and the lower sign the black hole horizon. When these periods differ, a single Euclidean section cannot be smooth at both horizons. We will assume (quantum) states that smoothly connect to the Nariai limit where each horizon can thermally emit a charge of either sign at the respective horizon's temperature, providing four channels \cite{ParikhWilczek,Aalsma:2023mkz}, with the two up-charge channels entropically suppressed.

As shown in App. \ref{app:instanton}, the action of the instanton mediating the decay is the Euclidean time period multiplied by the energy relative to the horizon whose Euclidean geometry is made smooth. As before, we use coordinates adapted to the near-horizon region, in which the two horizons are located at $u=u_\pm=\pm1 + \epsilon k/2 +{\cal O}(\epsilon^2)$. Writing $q_\pm=\pm q$ and choosing the emitting horizon independently, we obtain
\beq
I(q_\pm;u_\pm)=\max_{u_b\le u\le u_c}\left\{\tilde\beta_\pm\Big[m\sqrt{f(u)/f(r_{\cal O})}
+q_\pm\big(\tilde\Phi(u)-\tilde\Phi(u_\pm)\big)\Big]\right\} ~.
\label{eq:Sdef}
\eeq

Tildes denote Bousso-Hawking normalization. The potential difference is evaluated in a gauge regular at the selected horizon, where the Euclidean time circle contracts and single-valuedness of the potential enforces it to vanish. This implies different (gauge) choices for the two horizons.

We recognize the action as the inverse temperature times the energy of the particle expressed in Bousso-Hawking normalization. This implies that, to find the maximum of the action, which determines the location of the instanton, we have to extremize this energy. This corresponds to the critical points of the potentials $V_\pm(u)$. We note that this condition is independent of the choice of normalization of the timelike Killing vector. We summarize the location of the maxima associated with the four channels and the value of the action in the exact Nariai limit $\epsilon=0$ in Tab. \ref{tab:decay_channels}.
\begin{table}[t]
\centering
\begin{tabular}{llccl}
\toprule
Channel & Charge & Regular at? & Saddle & $I/\tilde\beta$\\
\midrule
(i) Black hole emits $+q$ & $+q$ & $r_b$ & $u=-y$ & $m_\star-qE_{\cal O}\ell_2$\\
(ii) Cosmological horizon emits $-q$ & $-q$ & $r_c$ & $u=+y$ & $m_\star-qE_{\cal O}\ell_2$\\
\midrule
(iii) Cosmological horizon emits $+q$ & $+q$ & $r_c$ & $u=-y$ & $m_\star+qE_{\cal O}\ell_2$\\
(iv) Black hole emits $-q$ & $-q$ & $r_b$ & $u=+y$ & $m_\star+qE_{\cal O}\ell_2$\\
\bottomrule
\end{tabular}
\caption{Static worldline instantons for the four horizon channels at exact Nariai. The saddles lie at the critical points of $V_\pm(u)$. For $qE_{\cal O}>0$, channels (i) and (ii) are dominant, with channels (iii) and (iv) suppressed in the entropy difference.}
\label{tab:decay_channels}
\end{table}

The two Nariai actions agree with the downward and upward Schwinger exponents in $\mathrm{dS}_2$ \cite{Frob:2014zka}. For $m\gg qE_{\cal O}\ell_2$, both are approximated by the thermal exponent $2\pi\ell_2m$, signaling that these processes can be understood as charged Hawking radiation. 

In asymptotically flat RN, channels (ii) and (iii) are absent. No extremum for a negative charge exists outside a positively charged RN black hole. For a non-extremal black hole in flat space, an exterior maximum of $V_+$ exists when $qQ/(4\pi)>G \, Mm$. At extremality, $M=Q/\sqrt{4\pi G}$, the force inequality becomes $m<q/\sqrt{4\pi G}=\sqrt{2}\,q \,\Mpl$, which is the Weak Gravity Conjecture (WGC) \cite{Arkani-Hamed:2006emk,Gibbons75,ChenKimLinSun}.

\subsubsection*{Decay rate}
For each radial scattering channel, modes normalized over a long interval $\Delta t$ have Killing-energy spacing $2\pi/\Delta t$. The incident mode measure per unit Killing time is therefore $d\omega/(2\pi)$ \cite{Brout:1995rd}. We weight the discharge events by the semiclassical expression $e^{-I(\omega)}$, with\footnote{The exponent is invariant under a common rescaling of the Killing generator, energy, and inverse temperature.}

\beq\label{eq:probability}
I(\omega)=2\!\int_{r_L}^{r_R}dr\,|p_r|+\beta_b\,(\omega-q\Phi_b)\,\Theta(\omega-q\Phi_b)+\beta_c\,(q\Phi_c-\omega)\,\Theta(q\Phi_c-\omega)~.
\eeq
The first term is the radial WKB exponent. The other two terms are the Boltzmann exponents for drawing a quantum excitation from the corresponding horizon. This prescription assigns the outgoing modes of each horizon its own temperature, as alluded to before. At $\omega=\omega_+$ the radial barrier disappears and \eqref{eq:probability} reduces to the static action of channel (i) in Tab.~\ref{tab:decay_channels}. At $\omega=-\omega_-$ it reduces to that of channel (ii).

Since $d\tau=\epsilon\,dt$ and $d\omega=\epsilon m_\star\,dx$ to the order used here, the modeled charge and energy fluxes per unit $\tau$ are
\beq \label{eq:fluxes}
{\cal F}_Q = q \int_{-1}^{1}\frac{dx \,m_\star}{2\pi} {\cal N}(x) e^{-I(x)} ~, \qquad  {\cal F}_E=\int_{-1}^{1}\frac{dx\,m_\star}{2\pi}\omega(x){\cal N}(x)e^{-I(x)} ~,
\eeq
where $\mathcal N(x)$ is the transverse-mode contribution to the prefactor, evaluated in App.~\ref{app:one_loop}. It is normalized in such a manner that ${\cal N}(x)=1$ if we restrict to the zero mode ($s$-wave) on the transverse sphere. The remaining factor $m_\star$ ensures that one obtains the standard Schwinger rate in the large field or small mass limit, when expressed as the flux per unit spacetime volume.

For a stationary sequence of discharge events, each event transfers the same charge and Killing energy between the horizons regardless of the intermediate counting surface. These integrals describe the selected discharge channels in the stated energy window. We are interested in the ratio of the energy and charge flux, which will tell us how much energy it costs to emit a small unit of charge, in the probe limit, so as long as the spacetime is described by an approximate RN-dS geometry. Note that this does not necessarily mean that the particle emission rate is suppressed. For small enough charge quanta this does allow unsuppressed rates of emission, and in that sense generalizes the analysis of \cite{Montero:2019ekk}.

\subsection{Decay of (near-)Nariai black holes}
We now evaluate the flux ratio for the decay channels in the energy window $-1\leq x\leq1$. Inserting \eqref{eq:energy_para} into the expressions for the fluxes gives

\beq \label{eq:TotFluxRatio}
\frac{\mathcal F_E}{\mathcal F_Q}=\Phi_{\cal O}+\epsilon\frac{m_\star}{q}\mathcal X+\epsilon^2\frac{\omega^{(2)}}{q}+{\cal O}(\epsilon^3) ~,
\eeq
where
\beq
\mathcal X\equiv\langle x\rangle=\frac{\int_{-1}^{1} x\,\mathcal N e^{-I}\,\mathrm dx}{\int_{-1}^{1}\mathcal N e^{-I}\,\mathrm dx} \in[-1,1] ~.
\eeq
In the exact Nariai limit, $\epsilon\to0$, the flux ratio reproduces \eqref{eq:FluxRelaExactNariai}. Since $|\mathcal X|\leq1$, this limiting ratio is independent of the relative weights of the channels in the window. It agrees with the tangency of the leading mean response derived from the conserved currents for a stationary, homogeneous, horizon symmetric state.

The coefficient of the linear correction is proportional to $\lim_{\epsilon\to0}\mathcal X$. To evaluate it, we separate the tunneling and thermal contributions to the action and use the near-Nariai expansions of the energy, potentials, and temperatures. This gives
\beq
\lim_{\epsilon\to 0}I(\omega) \equiv I_0 = 2\pi\ell_2m_\star\left(1-\frac{|x+y|+|x-y|}{2} +(x-y)\Theta(x-y)-(x+y)\Theta(-x-y)\right) ~.
\eeq
Tab. \ref{tab:nariai_action_contributions} gives the tunneling and thermal contributions in each energy interval.

\begin{table}[t]
    \centering
    \begin{tabular}{c|cccc}
        \toprule
        Energy range
        & $I^{(0)}_{\rm tun}$
        & $I^{(0)}_b$
        & $I^{(0)}_c$
        & $I_0$ \\
        \midrule
        $-1\leq x<-y$ & $1+x$ & $0$ & $-x-y$ & $1-y$ \\
        $-y\leq x\leq y$ & $1-y$ & $0$ & $0$ & $1-y$ \\
        $y<x\leq 1$ & $1-x$ & $x-y$ & $0$ & $1-y$ \\
        \bottomrule
    \end{tabular}
    \caption{Leading contributions in the Nariai limit, in units of $2\pi\ell_2m_\star$. The total action is independent of $x$.}
    \label{tab:nariai_action_contributions}
\end{table}

The action is constant throughout the window $-1\leq x\leq1$ and equals
\beq
I_0 = 2\pi \ell_2m_\star(1-y) =2\pi \ell_2(m_\star-qE_{\cal O}\ell_2) ~.
\eeq
This reproduces the action of the static instantons (i) and (ii) in Tab. \ref{tab:decay_channels}. All the tunneling and pair creation processes, at different energies in the window, therefore carry the same exponential weight. This is a direct consequence of the symmetries in the Nariai limit: the distinction between tunneling and pair creation is observer dependent and in the Nariai limit all static, free-falling, observers are related by the $\dS_2$ symmetries. 
For a state invariant under horizon exchange and charge conjugation, the remaining spectral weight should be even, $\mathcal N_0(-x)=\mathcal N_0(x)$. The transverse factor computed in App. \ref{app:one_loop} indeed has this property. Hence we conclude
\beq
\lim_{\epsilon\to0}\mathcal X = \frac{\int_{-1}^{1} x\,\mathcal N_0(x)e^{-I_0}\,\mathrm dx}{\int_{-1}^{1}\mathcal N_0(x)e^{-I_0}\,\mathrm dx} = 0 ~.
\eeq
And therefore the leading correction to the flux ratio \eqref{eq:TotFluxRatio} only appears at quadratic order in $\epsilon$, which we will compute next.

\subsubsection*{Fluxes to quadratic order}
Three effects enter the flux ratio at quadratic order in $\epsilon$. The static sphere shifts at fixed charge, changing the electrostatic potential. The energy-window center shifts by $\epsilon^2\omega^{(2)}$. Finally, changes in the action and spectral prefactor alter the mean $\mathcal X$. The first two corrections follow from the near-Nariai expansion. The third requires the first-order corrections to the action $I(\omega)$ and prefactor $\mathcal N(x)$. We write $I(\omega)=I_0+\epsilon I_1(x)+{\cal O}(\epsilon^2)$.

To compute the quantum tunneling contribution to the action, it is convenient to set $u=v+\epsilon k v^2/2$. This fixes the two horizons at $v=\pm1$ through first order. We then expand the radial momentum and the measure $du=(1+\epsilon kv)\,dv$ in the tunneling integral. For the thermal contributions we expand both the inverse temperatures and the electric potentials at the horizons. Writing
\beq
    \lambda \equiv y(1-y^2)
        \left(\frac{\ell_2}{r_{\cal O}}-\frac{k}{2}\right) ~,
    \qquad A(x)\equiv (ky-\lambda)x ~,
\eeq
the black hole and cosmological thresholds $\omega=q\Phi_b$ and $\omega=q\Phi_c$ occur at $x_b=y+\epsilon\lambda+{\cal O}(\epsilon^2)$ and $x_c=-y+\epsilon\lambda+{\cal O}(\epsilon^2)$, respectively. Tab. \ref{tab:nariai_action_first_order} gives the first-order contributions at fixed $x$.

\begin{table}[t]
    \centering
    \begin{tabular}{c|cccc}
        \toprule
        Energy range & $I_{\rm tun}^{(1)}$ & $I_b^{(1)}$
                     & $I_c^{(1)}$ & $I_1$ \\
        \midrule
        $-1\leq x\leq -y$ & $A(x)+ky-\lambda$ & $0$
                          & $-k(x+y)+\lambda$ & $A(x)-kx$ \\
        $-y<x\leq y$      & $A(x)-kx$ & $0$ & $0$ & $A(x)-kx$ \\
        $y<x\leq 1$       & $A(x)-ky+\lambda$ & $-k(x-y)-\lambda$
                          & $0$ & $A(x)-kx$ \\
        \bottomrule
    \end{tabular}
    \caption{First-order tunneling and thermal action coefficients at fixed $x$, in units of $2\pi\ell_2m_\star$. Within ${\cal O}(\epsilon)$ of a threshold, the separate contributions use the shifted thresholds $x_b,x_c$. Their sum is smooth to this order.}
    \label{tab:nariai_action_first_order}
\end{table}

In the pair creation process (the middle energy range) the entire correction comes from tunneling. In each outer interval the thermal contribution cancels the additional terms in the tunneling action, leaving the same linear function of $x$ throughout the window. Using $I_0=2\pi\ell_2m_\star(1-y)$, we find
\beq
    I(\omega)=I_0\bigl(1-\epsilon\vartheta x\bigr)+{\cal O}(\epsilon^2),
    \qquad
    \vartheta=k+y(1+y)
        \left(\frac{\ell_2}{r_{\cal O}}-\frac{k}{2}\right).
\eeq
The exponential weight $e^{-I(\omega)}$ favors higher-energy channels when $\vartheta>0$ and lower-energy channels when $\vartheta<0$. We next evaluate the transverse contribution to $\mathcal N(x)$.

For a charged scalar, each angular momentum $n$ on the two-sphere contributes $2n+1$ modes at the same Killing energy $\omega=\bar\omega+\epsilon m_\star x$. We approximate the transverse factor $\mathcal N(x)$ by summing the leading radial WKB weight over angular modes and treating the discrete sum as a continuum. App. \ref{app:one_loop} gives
\beq
    \mathcal N(x)\simeq
    \frac{r_{\cal O}^2m_\star}{\pi\ell_2}
    \left[1-3\epsilon\lambda x+{\cal O}(\epsilon^2)\right],
    \qquad
    \lambda=y(1-y^2)
    \left(\frac{\ell_2}{r_{\cal O}}-\frac{k}{2}\right).
    \label{eq:one-loop}
\eeq
At exact Nariai the angular factor is constant across the energy window
and cancels from the normalized mean $\mathcal X=\langle x\rangle$.
At first order it gives greater weight to the lower-energy channels
since $\lambda>0$ for $0<y<1$ on the charged Nariai branch.
Combining this result with
$I(\omega)=I_0(1-\epsilon\vartheta x)+{\cal O}(\epsilon^2)$, we write
\beq \label{eq:nariai-mean-x-transverse}
\mathcal X = \frac{\int_{-1}^{1} x\,[1+\epsilon(I_0\vartheta-3\lambda)x]\,\mathrm dx}{\int_{-1}^{1}[1+\epsilon(I_0\vartheta-3\lambda)x]\,\mathrm dx}+{\cal O}(\epsilon^2) = \frac{\epsilon}{3}(I_0\vartheta-3\lambda)+{\cal O}(\epsilon^2) ~,
\eeq
where the factor $1/3$ is the uniform mean of $x^2$ over $[-1,1]$. We expand in $\epsilon$ at fixed particle and background parameters, so that $\epsilon |I_0\vartheta|$ and $\epsilon|\lambda|$ are small. 

Collecting the three terms through quadratic order in $\epsilon$ in \eqref{eq:TotFluxRatio}, we obtain
\beq \label{eq:QuadraticFluxes}
\frac{\mathcal F_E}{\mathcal F_Q} - \Phi_N = \Phi_N\epsilon^2\left(\frac1{2D}+\frac{(D+1)y^2}{3D^2}+\frac{I_0\vartheta-3\lambda}{3y\sqrt{D}}\right) + {\cal O}(\epsilon^3) ~,
\eeq
where we can rewrite
\beq \label{eq:thetainD}
\vartheta = \frac{2(2D-1)+(D+1)y(1+y)}{3D^{3/2}} ~.
\eeq
The first term comes from the shift of the static sphere at fixed charge and is positive for $0<D<1$. The second comes from the shift $\omega^{(2)}$ of the energy-window center and is also positive. The third depends on the relative populations of the channels and can have either sign. The sign of the sum determines whether discharge increases or decreases the gap to the Nariai boundary.

\subsection{Evolution in the different regimes}
In Sec. \ref{sec:FluxNearNariai} we showed that an initially positive gap $\mathcal G=M_N(Q)-M$ remains positive over a finite discharge interval if $\mathcal B=({\rm d}\mathcal G/{\rm d}\mathcal S)/\mathcal G$ has a uniform lower bound along the trajectory. This allows evolution toward the Nariai boundary.

The quadratic flux correction gives the leading coefficient in this evolution law for the channels included in our model. We evaluate
\beq
\frac{d{\cal G}}{d{\cal S}} =\frac{{\cal F}_E}{{\cal F}_Q}-\Phi_N ~,
\eeq
using \eqref{eq:QuadraticFluxes}. We will separately consider unsuppressed emission with $I_0<1$ and suppressed emission with $I_0\gg1$. The unsuppressed regime is the most relevant one for the FL bound, which contains the massless limit, for which the result simplifies. In both cases we can only trust our analysis in the probe regime, which implies that the amount of energy and charge lost in a $\dS_2$ timescale should be small, in order that the geometry can be well approximated by a RN-dS geometry throughout the discharge process. 

\subsubsection*{Suppressed regime}
In the suppressed regime $I_0\gg 1$. Using $1-y=I_0/(2\pi\ell_2m_\star)$, we can write the third correction term in \eqref{eq:QuadraticFluxes} as
\beq
    \frac{I_0\vartheta-3\lambda}{3y\sqrt{D}}
    = \frac{I_0}{9yD^2}
      \left[2(2D-1)+(D+1)y(1+y)
      \left(1-\frac{3}{2\pi\ell_2m_\star}\right)\right] ~,
\eeq
where the last factor includes the transverse prefactor correction.

Since $2\pi\ell_2m_\star=I_0/(1-y)\gg1$, all three terms are positive for $D\geq 1/2$. This corresponds to Nariai black holes with a charge below (or at) the LN intersection.

For black holes above the LN intersection, $0<D<1/2$, the sign also depends on the particle mass. At fixed background and $q$,
\beq
y =\left(1+\frac{m^2}{q^2 E_N^2\ell_2^2}\right)^{-1/2} ~,
\eeq
decreases as $m$ increases. The coefficient of $I_0$ changes sign when $\vartheta=0$, or $(D+1)y(1+y)=2(1-2D)$. We denote the corresponding values by
\beq
    y_{\rm c}=\frac12\left(\sqrt{\frac{9-15D}{1+D}}-1\right),
    \qquad
    m_{\rm c}=qE_N\ell_2\sqrt{y_{\rm c}^{-2}-1} ~,
\eeq
For $m>m_{\rm c}$, the term proportional to $I_0\vartheta$ is negative. The gap shrinks when the full coefficient in \eqref{eq:QuadraticFluxes} becomes negative. At finite $I_0$ its zero can differ from the zero of $\vartheta$. On a compact, nondegenerate charge interval for which the flux expansion and the lower bound on $\mathcal B$ are uniform, the no-crossing argument of Sec. \ref{sec:FluxNearNariai} still applies.

It is now intriguing to compare $m_{\rm c}$ with the mass $m_{\rm WGC}$ of an extremal asymptotically flat RN black hole of charge $q$. The flat-space electric WGC requires a state satisfying
\beq
m\leq m_{\rm WGC},\qquad m_{\rm WGC}\equiv\frac{|q|}{2\sqrt{\pi G_N}} ~.
\eeq
Using $|q|E_N\ell_2=m_{\rm WGC}\sqrt{(1-D)/(2D)}$ and the equation defining $y_{\rm c}$, we obtain
\beq
\frac{m_c^2}{m_{\rm WGC}^2} = 2 +\frac{(1-y_c)(1+3y_c+y_c^2)}{y_c^2(y_c+2)} > 2 ~,
\eeq
since $0<y_c<1$ for $0<D<1/2$. Thus $m\leq m_{\rm WGC}$ implies $m<m_{\rm c}$ and $\vartheta>0$. The full modeled correction is also positive for such a particle. Indeed, $y^2\geq(1-D)/(1+D)$, and the quadratic coefficient can be written as
\beq
 \frac{I_0}{9yD^2}\big[2(2D-1)+(1+D)y(1+y)\big]
 +\frac{D-2+4(1+D)y^2}{6D^2} ~.
\eeq
The square bracket is at least $3D-1+\sqrt{1-D^2}>0$, and the numerator of the second term is at least $2-3D>0$ on this branch.

Combining this result with the low-charge branch, the discharge channel of a WGC-satisfying species gives
\beq
\text{Suppressed emission:}\qquad \frac{d{\cal G}}{d{\cal S}}>0 ~.
\eeq
assuming the decay is mediated by a particle satisfying the WGC.

\subsubsection*{Unsuppressed regime}
For $I_0<1$, as in the suppressed case, the only contribution in \eqref{eq:QuadraticFluxes} that can be negative is the one arising from a nonuniform energy population.

However, in the massless limit $m=0$ we have $y=1$ and $I_0=\lambda=0$. Thus $\langle x\rangle={\cal O}(\epsilon^2)$ within the spectral approximation above. Only the shift of the static-sphere potential and the shift $\omega^{(2)}$ of the energy-window center contribute to the quadratic correction. Both terms are positive, so the gap grows and near-Nariai black holes evolve towards the interior of the sharkfin.

Next, consider unsuppressed emission at nonzero mass, $m>0$ and $0<I_0<1$. We assume the the approximation $D\ell_2m_\star\gg1$ used in App. \ref{app:one_loop} to compute ${\cal N}(x)$. Since $I_0=2\pi\ell_2m_\star(1-y)$,
it follows that
\beq
    \frac{1-y}{D}=\frac{I_0}{2\pi D\ell_2m_\star}\ll1~.
\eeq
Expanding \eqref{eq:one-loop} and \eqref{eq:thetainD} at fixed $I_0$ then gives the third contribution to the flux ratio,
\beq
    \frac{I_0\vartheta-3\lambda}{3y\sqrt D}
    =\frac{2I_0}{3D}
     \left(1+{\cal O}\!\left(\frac{1}{D\ell_2m_\star}\right)\right)>0~.
\eeq
Thus, within the specified approximations and for sufficiently small $\epsilon>0$, we obtain
\beq
\text{Unsuppressed regime:} \qquad \frac{d{\cal G}}{d{\cal S}} > 0 ~,
\eeq
and the modeled discharge increases the gap to the Nariai boundary.

\section{From slow to instantaneous discharge}
\label{sec:fast}

The results of Sec.~\ref{sec:fluxes} and~\ref{sec:DetailedDecay} describe a discharge that is slow: the charge changes little during the time it takes the carriers to cross the throat. This taught us something important nevertheless: the leading energy cost, up to second order in the near-Nariai expansion, for any charge and for light charged excitations, always exceeds the slope of the Nariai boundary. Above the LN intersection neutral and heavy charge fluxes are governed by the (opposite) temperature difference between the black hole and the cosmological horizon, and the evolution can be directed towards the boundary, but never crosses it. In all cases this can be understood as a consequence of electrostatic energy loss: positive charge leaving the cosmological horizon always implies a minimal energy cost, ensuring that the background remains inside the regular RNdS sharkfin. 

In this section we ask what survives when the slow discharge condition is dropped, along the lines of the instantaneous discharge considered in \cite{Montero:2019ekk}. The answer depends on a single question, namely where the energy of the electric field goes. If it passes the cosmological horizon with the charge carriers, the slow discharge conclusion can be generalized and the black hole ends up in the interior of the sharkfin for any rate of discharge, and no bound on the charged particle mass is needed. If the electric field energy stays behind as radiation, the outcome crucially depends on the initial data. We study both scenarios separately. In Sec.~\ref{sec:fast-shell} we consider the situation that the charge carriers transport energy outward on a spherical shell. In Sec.~\ref{sec:fast-radiation} the electric field is converted locally into radiation, and we follow the quasi-local mass of the homogeneous geometry during collapse.

Before doing so, we should first clearly distinguish the fast and slow regimes. Using the expression for the flux \eqref{eq:fluxes} and \eqref{eq:one-loop}, the fraction of the charge lost per throat time in the limit $\epsilon\to0$ is
\begin{equation}
\alpha\equiv\frac{\ell_2{\cal F}_Q}{Q}=\frac{q\,m_\star^2r_N^2}{\pi^2Q}\,e^{-I_0}
\;\xrightarrow{\;m\to0\;}\;\frac{q^2}{4\pi}\,\frac{qE_N\ell_2^2}{\pi^2}\,.
\end{equation}
in Sec.~\ref{sec:fluxes} and~\ref{sec:DetailedDecay} we always assumed $\alpha\ll1$. Unsuppressed emission, $I_0\lesssim1$, is compatible with this only for very small charges $q\ll(M_{\rm Pl}\ell)^{-1/3}$. Otherwise unsuppressed emission is fast, $\alpha\gtrsim1$, and the electric field is screened within a $\dS_2$ throat time.

\subsection{Scenario 1: discharge on an outgoing shell}
\label{sec:fast-shell}

Spherical symmetry provides a quasi-local mass for every sphere, the Misner-Sharp mass \cite{Misner:1964je}, from which we
subtract the cosmological contribution,
\begin{equation}\label{eq:MS}
m_{\rm MS}=\frac{r}{2G}\Big(1-\frac{r^2}{\ell^2}-\nabla_\mu r\nabla^\mu r\Big)\,.
\end{equation}
In the outgoing-shell model, the decrease in the electric field supplies energy to the carriers as they move outward. In each vacuum region \eqref{eq:MS} gives $m_{\rm MS}(r)=M-Q^2/(8\pi r)$. We can therefore read off the energy carried through a sphere from the jump in $m_{\rm MS}$ across the shell. Let a charge $\delta Q=Q-Q'$ leave a sphere of radius $r_s$ in the static region on a null shell. The radius of the shell is continuous, but the null junction condition allows a jump  in the mass, given by \cite{Poisson:2002nv}
\beq
E_s \equiv m_{\rm MS}^{\rm out}-m_{\rm MS}^{\rm in}=r_s[f_{\rm in}(r_s)-f(r_s)]/(2G)\ge0 ~,
\eeq 
where we assume the null energy condition holds. Here $f$ is the original exterior blackening factor. Writing $\mu_{Q}(r)\equiv\frac{r}{2G}\big(1-\frac{r^2}{\ell^2}+\frac{GQ^2}{4\pi r^2}\big)$
for the mass at which a sphere of radius $r$ is a horizon, the new distance from the Nariai boundary is
\begin{equation}\label{eq:ineq}
\;{\cal G}'=\Big[M_N(Q')-\mu_{Q'}(r_s)\Big]+\frac{r_sf(r_s)}{2G}+E_s\;\ge\;0\; ~.
\end{equation}
The bracket is non-negative because $M_N(Q')$ is the maximum of $\mu_{Q'}(r)$ for $r\ge r_{\rm ext}(Q')$, where $r_{\rm ext}(Q')$ is the extremal (cold) horizon radius at charge $Q'$: it is the largest mass a horizon can have at that charge. For a sub-extremal initial black hole and $|Q'|\le|Q|$, this condition holds automatically because $r_{\rm ext}$ increases with $|Q|$, so a sphere in the static region satisfies $r_s\ge r_b\ge r_{\rm ext}(Q)\ge r_{\rm ext}(Q')$. The term involving $f(r_s)$ is non-negative because the sphere lies in the static region. Equality requires $E_s=0$ and the charge to leave from a horizon with $r_s=r_N(Q')$. Hence removing charge from a sphere of a sub-extremal solution, in any amount (up to complete discharge, $|Q'|\le|Q|$), cannot take the solution across the Nariai line. No property of the emitted charges enters. A rest mass only increases the energy carried away, see \eqref{eq:particle_energy}. The energy removed in this process is $M-M'=\bar\Phi(r_s)\,\delta Q + E_s$, with $\bar\Phi$ the mean of the potential at $r_s$ before and after. This is essentially the first law \eqref{eq:firstlaws}, completed by the self-energy of the emitted charge.

Thus, if the charge leaves on a single positive-energy outgoing shell, the mass parameter behind the shell satisfies $M'\leq M_N(Q')$, even when a finite fraction of the charge is removed in one step. Avoiding the Nariai edge in this model therefore requires no lower bound on the mass of the charge carriers. The shell may contain many charge carriers, since the bound depends only on its total energy and net charge. For a sequence of distinct outgoing shells, the bound applies at each step provided each shell has nonnegative energy, reduces the magnitude of the enclosed charge, and leaves from the static region. Next we will consider what happens when the electric field energy remains in the throat as radiation.

\subsection{Scenario 2: energy does not leave the throat}
\label{sec:fast-radiation}

We now consider a separate model in which the field energy remains in the throat. We first follow the mass of a sphere from the discharge slice into the collapse, and then examine the focusing of radial light rays.

In \cite{Montero:2019ekk} the fast discharge of a Nariai black hole is modeled as follows. The pairs screen the field and annihilate on a time scale short compared with the $\dS_2$ scale, so that on one spacelike slice the field and the charged matter are replaced by radiation of the same energy density. The geometry is taken homogeneous along that slice (setting $\ell=1$),
\begin{equation}\label{eq:KS}
\dd s^2=\frac1{r(\eta)}\big(-\dd\eta^2+a(\eta)^2\dd x^2\big)+r(\eta)^2\dd\Omega^2\,,
\end{equation}
which before the discharge is the Nariai solution with $r=r_N$ and $a\propto e^{\kappa\eta}$,
$\kappa^{-1}=\sqrt{r_N}\,\ell_2$. With $s=r^2$ and radiation density $\varrho=\varrho_0\,r^{-2}a^{-4/3}$ (setting $a=1$ at discharge),
$8\pi G\varrho_0=1-3r_N^2$, the transverse sphere obeys
\begin{equation}\label{eq:sddot}
\ddot s=\frac{3s-1}{\sqrt s}-\frac{1}{\sqrt s}\,\frac{8\pi G\varrho_0}{3\,a^{4/3}}\,.
\end{equation}
Both terms are negative for a charged Nariai sphere, since $s=r_N^2<\tfrac13$. The sphere collapses to
zero size in a finite time. This is the crunch of \cite{Montero:2019ekk}. 

The two terms have a clear meaning. The first is the removal of the flux: without the electric field, the equilibrium radius of the sphere is the neutral Nariai radius $1/\sqrt3$, so every charged Nariai sphere is suddenly too small. The second term is the radiation. At the moment of discharge the radiation term is always $1/3$ times the flux term, for every initial charge, and then decreases further as a consequence of the scale factor. The collapse can therefore predominantly be associated to the removal of the flux at fixed sphere size. We first ask what state this produces.

We reinstate $\ell$ in the Misner-Sharp mass \eqref{eq:MS}. Since $m_{\rm MS}$ depends only on the radius of the transverse sphere and on how the radius varies around it, it is unchanged when the charge is removed at fixed geometry, whatever the field energy turns into. In the Nariai solution every sphere is marginal, $\nabla_\mu r\nabla^\mu r=0$, so immediately after a complete discharge
\begin{equation}\label{eq:mN}
m_{\rm MS}=\frac{r_N}{2G}\Big(1-\frac{r_N^2}{\ell^2}\Big)<M_N(0)=\frac{\ell}{3\sqrt3\,G}\,,
\end{equation}
with equality only for $r_N=\ell/\sqrt3$, the neutral black hole. 

At the instant of discharge, the initially marginal spheres of the Nariai throat all have a radius $r_N<\ell/\sqrt{3}$ and Misner–Sharp mass equal to a sphere on a black hole horizon of a neutral Schwarzschild–de Sitter solution below the Nariai mass. As the radiation-filled throat contracts, these spheres become future trapped, as they would in a black hole interior.

This changes the situation as compared to the model where energy leaves the throat in two ways. First, \eqref{eq:mN} fixes the mass only at the instant of discharge. Since $\dot r=0$ on that slice, the pressure-work term below vanishes initially. The radial pressure of the radiation then starts doing work on the collapsing sphere
\begin{equation}\label{eq:mdot}
\dot m_{\rm MS}=-\frac{4\pi\varrho_0}{3\,a^{4/3}}\,\dot r>0\,,
\end{equation}
and the limiting mass depends on $a(\eta)$, that is, on the slice on which the discharge is imposed. For the expanding slice used in \cite{Montero:2019ekk} we find that it stays below the neutral Nariai mass for every charge tested away from the ultracold point, see App. \ref{app:adiab_discharge} for details. Interestingly, we did find that for a time-symmetric slice it ends slightly above the neutral Nariai mass for judiciously chosen initial conditions. The statement in \cite{Montero:2019ekk} that the discharged geometry exceeds the neutral Nariai mass is therefore slice dependent, needs to be checked in every case, and does in fact not hold on the slice they selected.

Second, a radial light ray is focused by the radiation that crosses it. In the Nariai geometry every sphere is marginal in both null directions, so wherever radiation flows both ways the spheres become trapped at once and nothing escapes. Whether the collapse is global then depends on whether the initial data contain spheres that are not marginal. We now consider the following situations.

\begin{itemize}
\item {\bf Exact homogeneity:} All spheres on the slice are marginal and all collapse. This is the result of \cite{Montero:2019ekk}.

\item {\bf Planar slicing off the Nariai line:} A slice of \eqref{eq:KS} crosses both horizons.
Off the Nariai line it runs from the black hole singularity to future infinity, and the sphere radius
grows linearly along it. If the discharge takes place at $\eta=\eta_0$ (with $a(\eta_0)=1$), decreasing
$Q$ to $Q'$ and converting the lost field energy into radiation, the growing mode is
\beq \label{eq:planar}
r^2-r_N^2
=2r_N e^{\kappa(\eta-\eta_0)}
\left[\epsilon d-\frac{G(Q^2-Q'^2)}{14\pi D r_N}\right] ~,
\eeq
to first order in $\epsilon$ and $G(Q^2-Q'^2)/(4\pi D r_N^2)$. Here
$d$ is the signed proper distance along the initial planar slice measured from the $r=r_N$ sphere (positive toward the cosmological side). The discharge favors contraction, but spheres sufficiently far on the cosmological side have a
positive growing mode.

\item {\bf Data with an expanding exterior:} For a black hole that formed in de Sitter space, the initial data contain anti-trapped spheres beyond the cosmological horizon. By causality (for a discharge localized in the throat) and because the electric field energy density $\varrho\propto Q^2/r^4$ becomes negligible compared with $\Lambda$ at large $r$, sufficiently distant spheres continue to expand, and the crunch is confined to the black hole interior, at any discharge rate.
\end{itemize}

We conclude that the singularity theorems only guarantee the evolution towards a singular crunch for a finite region of the resulting geometry. In the latter two cases there is a natural interpretation of that finite region: inside the resulting black hole. The singularity theorems alone do not determine whether the singularity is global. 

To summarize, one positive-energy outgoing shell leaves the mass behind it at or below the Nariai bound, even for rapid discharge. Avoiding that edge in this model requires no Festina Lente lower bound. If the field energy instead is turned into radiation, the limiting quasi-local mass depends on the discharge slice. Generically, off-Nariai, the initial data is not expected to be exactly homogeneous, resulting in a final state with a crunch hidden behind a black hole horizon. 
For special initial data without any expanding or anti-trapped spheres, such as time-symmetric data on a closed slice, should be interesting to study more carefully, as they are expected to be a natural consequence of a Nariai quantum nucleation event. 

\section{Conclusions and outlook}
\label{sec:conclusion}

Summarizing, our analysis supports the following conclusions. First of all, for a stationary state invariant under horizon exchange combined with charge conjugation, the leading mean discharge of an exact Nariai black hole is tangent to the Nariai boundary. This result follows from symmetry. Defining a canonical energy flux that is centered around the static sphere as ${\cal F}_E-\Phi_{\cal O}{\cal F}_Q$, we find that this flux is odd under an exchange of horizons and charge conjugation. Combined with energy and charge conservation requires this flux combination to be independent of the position, forcing the centered energy flux to vanish. That fixes the mean energy lost per unit charge to the potential $\Phi_N$ at the static sphere. This result is independent of the emitted particle's mass and is consistent with the slow-emission result of \cite{Montero:2019ekk}, but now has a clear physical explanation. 

For near-Nariai solutions, we expanded the ratio of energy flux to charge flux through quadratic order in $\epsilon$. The shift of the static sphere and the shift of the energy window both increase this ratio. The change in the relative population of energies can have either sign. However, in the unsuppressed regime the gap grows such that near-Nariai black holes evolve towards the interior of the sharkfin. On the other hand, for sufficiently heavy particles on the branch above the lukewarm-Nariai intersection, whose flux is governed by the opposite temperature difference between the two horizons, as for neutral Hawking fluxes, the third contribution can dominate and the gap can shrink.

Nonetheless, in Sec. \ref{sec:fluxes} we derived a general no-crossing argument that applies to an initially positive gap. It requires control of the collective backreaction over a throat $\dS_2$ time, a nonvanishing discharge flux, and a family of states for which the fluxes obey the uniform bound in Sec.~\ref{sec:FluxNearNariai}. Under these assumptions the mean trajectory remains inside the Nariai boundary over a finite discharge interval, even if the gap shrinks. This argument requires neither exponential suppression nor a FL lower bound on the particle mass. 

We then extended our analysis to the fast discharge regime in Sec. \ref{sec:fast}. We found strong evidence that generically, for physically reasonable initial conditions, the final neutral state, after a full discharge, contains a crunching region contained within a black hole horizon, instead of a global crunch. Only when insisting on special, exactly homogeneous, initial conditions can the outcome be a globally crunching spacetime. This supports the general conclusion that no lower bound on the mass of a charged excitation is necessary to avoid decay to a globally singular spacetime. An example of special interest that we did not study in this work is the quantum nucleation of a Nariai black hole state, where one does expect the initial state to be homogenenous and time-symmetric. 

Throughout this work we have avoided the strongly coupled ultracold limit, which would clearly be an interesting target of a follow-up study. The coefficients of the near-Nariai expansion become singular as $D\to0$, so the present argument does not provide a uniform estimate in that limit. An effective two-dimensional description that includes the relevant quantum corrections and backreaction could clarify the dynamics near the ultracold point. We hope to come back to some of theses issues in later work, but we do not believe it will change the conclusion that no FL bound is required to avoid the singular decay of charged black holes in de Sitter space.

\subsection*{Acknowledgments}
We thank Mykhaylo Usatyuk and the authors of \cite{Montero:2019ekk} for useful discussions over the course of this work. We also thank the organizers of the Amsterdam String Summer Workshop 2026, where part of this work was completed. LA is supported by the President’s Postdoctoral Fellowship Program at the University of Minnesota Duluth. The work of PL and GS is supported in part by the DOE Award DE-SC0017647, and
a WARF Named Professorship, provided by the University of Wisconsin–Madison Office of the Vice Chancellor for Research with funding from the Wisconsin Alumni Research Foundation. During the course of this work, we used ChatGPT Astra 6.2, Claude and Gemini Neon to assist with computations, organizing the manuscript, and checking for typos.

\appendix

\section{Thermally assisted Schwinger effect and instantons}
\label{app:instanton}

Particle production in an RNdS background can be characterized by the vacuum persistence amplitude. For a charged scalar in fixed fields $A$ and $g$, integrating out the scalar gives the in-out effective action,
\beq
\braket{0_{\rm out},A,g|0_{\rm in},A,g}=\int \mathcal{D}\phi e^{iS[A,g,\phi]}\equiv e^{iS_\text{eff}}.
\eeq
The probability of producing one or more pairs in the spacetime region under consideration is
\beq
P_{\rm pairs}=1-|\braket{0_{\rm out},A,g|0_{\rm in},A,g}|^2
=1-e^{-2\,{\rm Im}\,S_{\rm eff}}\simeq 2\,{\rm Im}\,S_{\rm eff} ~.
\eeq
The last approximation holds when $2\,{\rm Im}\,S_{\rm eff}\ll1$. For a stationary decay rate $\Gamma$ integrated over the chosen spatial region and measured in a time interval $\Delta t$, $2\,{\rm Im}\,S_{\rm eff}=\Gamma\Delta t$. For a free complex scalar, the effective action is a functional determinant,
\beq
e^{iS_\text{eff}}=\left(\det{H_{A,g}}\right)^{-1}.
\eeq
Using the trace-log identity and the Schwinger time parametrization,
\beq
iS_\text{eff}=-\int d^4x\sqrt{-g}\int\frac{ds}{s}\braket{x|e^{-isH_{A,g}}|x}.
\eeq
With the $i\epsilon$ prescription applied to $H_{A,g}$, the Schwinger time $s$-integral is deformed to the imaginary axis and the Lorentzian time coordinate is continued to Euclidean time, which now allows the kernel to be expressed as a path integral over Euclidean paths with identified endpoints:
\beq \bal
S_\text{eff}=\int d^4x\sqrt{g}\int\frac{ds}{s}\int_{\xi(0)=x}^{\xi(s)=x}\mathcal{D}\xi e^{-S_\text{WL}[s,\xi]},
\eal \eeq
where the worldline action is $S_\text{WL}=\int_0^s d\lambda\left[\frac{1}{4}\left(\frac{D\xi}{d\lambda}\right)^2+qA_\mu \frac{D\xi^\mu}{d\lambda}+m^2\right]$. Using reparametrization invariance and taking, $\lambda\rightarrow s\lambda$ and $s\rightarrow sm^{-2}$, we arrive at
\beq
S_\text{WL}=\int_0^1d\lambda\left[s+\frac{m^2}{4s}\left(\frac{D\xi}{d\lambda}\right)^2+qA_\mu\frac{D\xi^\mu}{d\lambda}\right].
\eeq

We evaluate the worldline integral semiclassically by extremizing $S_{\rm WL}[s,\xi]$ with respect to $s$ and $\xi$. The periodic saddle fixes the leading exponential, and the Hessian determines its Gaussian fluctuations. Varying first with respect to $s$ gives
\beq
\frac{\delta S_\text{WL}[s,\xi]}{\delta s}=0\implies \bar{s}=\frac{m}{2}\sqrt{\int_0^1d\lambda\left(\frac{D\xi}{d\lambda}\right)^2},
\eeq
which reduces the worldline action to
\beq
S_\text{WL}=\int_0^1d\lambda\left[m\sqrt{g_{\mu\nu}\dot{\xi}^\mu\dot{\xi}^\nu}+qA_\mu \dot{\xi}^\mu\right],
\eeq
which is precisely the worldline action of a point particle in Euclidean space. The exponential part of the effective action is therefore determined by the action of the periodic Euclidean particle path $\bar{\xi}$,
\beq
\Gamma\propto e^{-S_\text{inst}},
\eeq
where $S_\text{inst}=S_\text{WL}[\bar{\xi}]$, and $\bar{\xi}$ satisfies the equation of motion
\beq
\frac{D^2}{d\lambda^2}\xi^\mu=\ddot{\xi}^\mu+\Gamma^\mu_{\rho\sigma}\dot{\xi}^\rho\dot{\xi}^\sigma=-qF^\mu_{\;\;\nu}\dot{\xi}^\nu.
\eeq
For a charged Nariai black hole, the Euclidean geometry is $S^2\times S^2$. The continued electric field threads the $(\tau,\rho)$ sphere. Its metric together with the transverse sphere is
\beq
ds^2=f(\rho)d\tau^2+\frac{d\rho^2}{f(\rho)}+r_N^2d\Omega^2, \; f(\rho)=1-\frac{\rho^2}{\ell_2^2}.
\eeq

In the radial sector the instanton is a circle on the $(\tau,\rho)$ sphere.\footnote{Spherical coordinates are also possible. The static coordinates make the Lorentzian continuation transparent.} In the formulas below, $\omega$ denotes the energy conjugate to throat time, with its electrostatic potential centered at $\rho=0$. On the Lorentzian side this energy is $(\omega_{\rm GH}-q\Phi_{\cal O})/\epsilon$ for charge $q$. There are two first integrals,
\beq \bc
f(\rho)\dot{\tau}^2+f^{-1}(\rho)\dot{\rho}^2=a^2\\
\frac{m}{a}f(\rho)\dot{\tau}+qA_0(\rho)=\omega
\ec. \eeq

\begin{figure}
    \centering
    \includegraphics[width=1\linewidth]{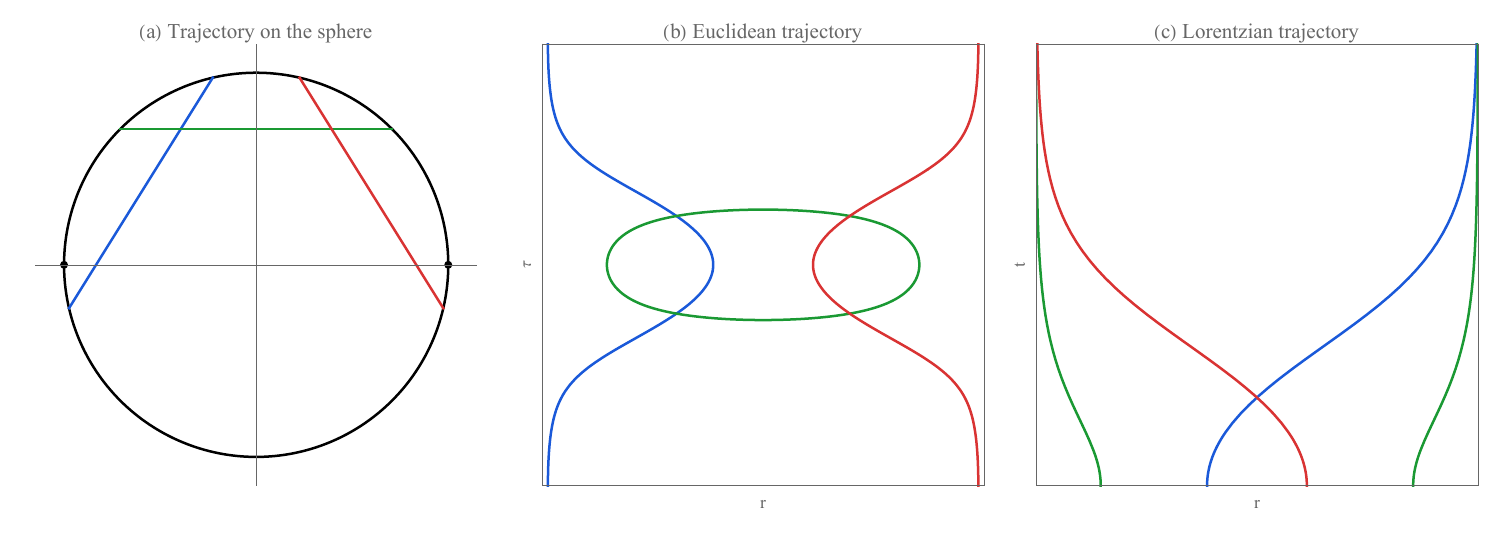}
    \caption{Instantons and their Lorentzian trajectories. Blue denotes an instanton wrapping the black hole pole at $r=r_b$, corresponding to emission of a positive charge. Red denotes an instanton wrapping the cosmological pole at $r=r_c$, corresponding to emission of a negative charge. Green denotes a non-wrapping instanton creating a pair between the horizons. The positive charge exits through the cosmological horizon, and the negative charge enters the black hole.}
    \label{fig:dS2_instantons}
\end{figure}

Eliminating $\dot\tau$ gives
\beq
\dot{\rho}^2=a^2\left[f(\rho)-\frac{(\omega+qE\rho)^2}{m^2}\right],
\eeq
with solution
\beq
\rho(\lambda)=-\frac{\omega qE\ell_2^2}{m_\star^2}+\frac{m\ell_2 B}{m_\star^2}\cos{z},
\eeq
with $m_\star=\sqrt{m^2+q^2E^2\ell_2^2},B=\sqrt{m_\star^2-\omega^2},z=\frac{a m_\star}{m\ell_2}\lambda$. The other first integral determines $\tau(\lambda)$,
\beq
\tan{\frac{\tau}{\ell_2}}=\frac{m m_\star\sin{z}}{qE\ell_2 B+m\omega \cos{z}},
\eeq
and we obtain the equation for the Euclidean trajectory
\beq \label{eq:Euclidean_trajectory}
-\omega \rho+B\sqrt{\ell_2^2-\rho^2}\cos{\frac{\tau}{\ell_2}}=qE\ell_2^2,
\eeq
leading to
\beq
\frac{\rho_\pm(\tau)}{\ell_2}=\frac{-qE\ell_2\omega\pm B\cos{\frac{\tau}{\ell_2}}\sqrt{m^2-B^2\sin^2{\frac{\tau}{\ell_2}}}}{m_\star^2-B^2\sin^2{\frac{\tau}{\ell_2}} }.
\eeq
These curves are circles on the Euclidean sphere with different orientations. The two roots must satisfy the unsquared trajectory Eq. \eqref{eq:Euclidean_trajectory} on the chosen branch. Continuing from a reflection-symmetric slice to Lorentzian time gives\footnote{For instantons in $\mathrm{AdS}_2$ and complex paths, see \cite{Castellano:2025yur,Castellano:2026gcc}.}
\beq
\frac{\rho_\pm(t)}{\ell_2}=\frac{-qE\ell_2\omega\pm B\cosh{\frac{t}{\ell_2}}\sqrt{m^2+B^2\sinh^2{\frac{t}{\ell_2}}}}{m_\star^2+B^2\sinh^2{\frac{t}{\ell_2}} }.
\eeq
Orienting each Lorentzian trajectory toward the future fixes the charge assignment.
For the discharge channels shown in Fig.~\ref{fig:dS2_instantons}, a non-wrapping instanton produces a pair between the horizons. The black-hole-pole instanton describes positive-charge emission, and the cosmological-pole instanton describes negative-charge emission.

The Lorentzian trajectories have turning points at $\rho_\pm^*\equiv\rho_\pm(t=0)$. These follow from the effective potentials
\beq
V_\pm(\rho)\equiv m\sqrt{1-\frac{\rho^2}{\ell_2^2}}\mp qE\rho,
\eeq
where classically a particle with energy $\omega_{\pm q}$ bounces off at $\omega_{\pm q}=V_\pm(\rho_\pm^*)$.
For example, when $qE\ell_2<\omega_{+q}<\sqrt{m^2+q^2E^2\ell_2^2}$, a positive charge has two turning points on $V_+(\rho)$ (Fig.~\ref{fig:tunneling}). They delimit the radial barrier for the trajectories associated with channels (i) and (iii) in Tab.~\ref{tab:decay_channels}. In the pair-creation interval $-qE\ell_2<\omega_{+q}<qE\ell_2$, the outer turning point is that of the positive charge and the inner one that of the negative charge. The energies of the pair satisfies $\omega_{+q}+\omega_{-q}=V_+(\rho_+^*)+V_-(\rho_-^*)=0$.

\section{Mass and charge evolution} \label{app:ChargeMassEvo}

In this appendix, we relate the changes in the charge and mass parameters of the RNdS black hole to the conserved matter currents. We first use the linearized Einstein-Maxwell equations and then derive the particle balance law using the Iyer-Wald approach.

\subsection{Quasi-static evolution}
We use the Einstein-Maxwell equations to track the black hole mass and charge in the quasi-static regime. In the static patch, we use the following metric ansatz for spherically symmetric perturbations of RNdS
\beq
\bal
ds^2 &= -e^{2\psi(t,r)}f(t,r)dt^2 + f(t,r)^{-1}dr^2+r^2d\Omega_2^2 ~, \\
f(t,r)&= 1-\frac{2G M(t,r)}{r} +\frac{G Q(t,r)^2}{4\pi r^2} -\frac{r^2}{\ell^2} ~.
\eal
\eeq
The electric flux through a sphere gives $Q(t,r)=4\pi r^2 e^{\psi(t,r)}F^{tr}$. The function $M(t,r)$ is defined by the parametrization of $f$ above. The vacuum-subtracted Misner-Sharp mass inside the sphere is $M(t,r)-Q(t,r)^2/(8\pi r)$. In electrovacuum, $M$ and $Q$ reduce to the RNdS parameters. The $rt$ component of the Einstein equation and the radial Maxwell equation give
\beq \label{eq:MQ_change}
\bal
\partial_tM-\frac{Q}{4\pi r}\partial_t Q &= 4\pi r^2 {\cal T}^r_{\,\,\, t} ~, \\
\partial_t Q &= -4\pi r^2 e^{\psi}j^r ~.
\eal
\eeq
Our Maxwell equation is $\nabla_\nu F^{\mu\nu}=j^\mu$. For a radial electric field, the electromagnetic stress tensor has $T^r{}_t=0$, so \({\cal T}_{\mu\nu}\) in \eqref{eq:MQ_change} is the stress tensor of the additional matter.

We now linearize around RNdS, writing $(\psi,M,Q)=(\bar\psi+\delta\psi,\bar M+\delta M,\bar Q+\delta Q)$ with $\bar\psi=0$. The canonical energy current is
\beq
J^\mu = -{\cal T}^\mu_{\,\,\,\nu}\xi^\nu + \Phi j^\mu ~,
\eeq
where $\xi=\partial_t$ is the Gibbons-Hawking normalized Killing vector. In the stationary gauge with $A_t\to0$ at infinity, $\Phi=-A_\mu\xi^\mu=\bar Q/(4\pi r)$. The Lorentz force equation and Killing symmetry give
\beq
\nabla_\mu( {\cal T}^\mu_{\,\,\,\nu}\xi^\nu) = j^\mu\partial_\mu\Phi ~,
\eeq
so $\nabla_\mu J^\mu=0$ by charge conservation.

At fixed radius, the linearized balance equations are
\beq
\bal
\partial_t\delta M &= -4\pi r^2 J^r ~,  \\
\partial_t \delta Q &= -4\pi r^2 j^r ~.
\eal
\eeq
For a current \({\cal J}^\mu\), the integrated outward flux through a timelike world tube with outward unit normal $n^\mu$ is
\beq
{\cal F}_{\rm tot} = \int d\Sigma\,{\cal J}^\mu n_\mu ~,
\eeq
where $d\Sigma$ is the induced three-volume element. On the RNdS background the outward energy and charge fluxes per unit time $t$ are therefore
\beq
{\cal F}_{E} = 4\pi r^2J^r ~, \quad {\cal F}_Q = 4\pi r^2j^r ~.
\eeq
For stationary leading currents these fluxes are independent of $r$, and the time-dependent parts of $\delta M$ and $\delta Q$ agree at all radii. A stationary matter distribution can still contribute a time-independent radial offset. These balance equations require perturbative control of the cumulative backreaction over the time interval considered and apply at either suppressed or unsuppressed production rates.

For a point particle with mechanical four-momentum $p^\mu$ and charge $q$, the canonical energy is
\beq
\omega = -(p_\mu+qA_\mu)\xi^\mu ~.
\eeq
For radial motion, at an instant when the particle is at rest in the static patch, this becomes
\beq
\omega = m\sqrt{f(r)}+q\Phi(r) ~.
\eeq
If the particle accounts for the complete outward transfer between RNdS endpoints, the changes in the black hole parameters at probe order are
\beq
\Delta M = -\omega  ~, \quad \Delta Q = -q ~.
\eeq

\subsection{The Iyer-Wald formulation}

We use the Iyer-Wald approach \cite{Iyer:1994ys} to relate a charged particle crossing the cosmological horizon to the change in the RNdS mass and charge parameters.\footnote{For applications to thermodynamics, see \cite{Urano:2009xn,Yoshida:2024txh}.}

The Einstein-Maxwell action, with $\kappa^2=8\pi G$, is
\beq
S=\frac{1}{2\kappa^2}\int d^4x \sqrt{-g} (R-2\Lambda)-\frac{1}{4}\int d^4x\sqrt{-g} F^2,
\eeq
and the point charge has action
\beq \bal
S_p&=-m \int d\tau \sqrt{-g_{\mu\nu}\dot{X}^\mu\dot{X}^\nu}+q\int A_\mu dX^\mu\\
&=\int d^4x \sqrt{-g} \mathcal{L}_p=\int d^4x\sqrt{-g}\left(-\rho(x)+A_\mu j_p^\mu\right),\\
\rho(x)&=m\int d\tau \sqrt{-g_{\mu\nu}\dot{X}^\mu\dot{X}^\nu}\,\delta^{(4)}(x-X(\tau))/\sqrt{-g},\\
j_p^\mu(x)&=q\int d\tau\,\dot{X}^\mu\delta^{(4)}(x-X(\tau))/\sqrt{-g}.
\eal \eeq
We denote a Killing vector of the spacetime as $\xi^\mu$. To define the associated Noether charge, we first vary the Einstein-Maxwell action under the diffeomorphism generated by $\xi^\mu$
\beq \label{eq:variation}
\delta_\xi S=\int d^4x\sqrt{-g}(-\mathcal{E}_{grav}^{\mu\nu}\delta _\xi g_{\mu\nu} +\mathcal{E}_{EM}^\nu \delta_\xi A_\nu)+\int d^4x\sqrt{-g} \nabla_\mu \Theta^\mu,
\eeq
where
\beq \bc
\mathcal{E}_{grav}^{\mu\nu}\equiv \frac{1}{2\kappa^2}\left[G^{\mu\nu}+g^{\mu\nu}\Lambda-\kappa^2 T^{\mu\nu}\right]\\
\mathcal{E}_{EM}^\nu\equiv\nabla_\mu F^{\mu\nu}\\
\Theta^\mu\equiv \frac{1}{2\kappa^2}(g^{\mu\alpha}g^{\nu\beta}\nabla_\nu -g^{\alpha\beta}\nabla^\mu )\delta_\xi g_{\alpha\beta}-F^{\mu\nu}\delta_\xi A_\nu
\ec ,\eeq
with $T^{\mu\nu}$ being the electromagnetic stress tensor.

The diffeomorphism generates variations
\beq \label{eq:diffeo} \bc
\delta_\xi g_{\mu\nu}=\nabla_\mu\xi_\nu+\nabla_\nu\xi_\mu\\
\delta_\xi A_\nu=\nabla_\nu(A_\sigma\xi^\sigma)+\xi^\sigma F_{\sigma\nu}\\
\delta_\xi S=\int d^4x \sqrt{-g} \nabla_\mu(\xi^\mu\mathcal{L})
\ec, \eeq
which we insert into \eqref{eq:variation} to obtain
\beq
\nabla_\mu J^\mu=\mathcal{E}_{grav}^{\mu\nu}\delta_\xi g_{\mu\nu}-\mathcal{E}_{EM}^\nu \delta_\xi A_\nu,
\eeq
where the diffeomorphism associated Noether current is
\beq
J^\mu\equiv \Theta^\mu-\xi^\mu\mathcal{L}.
\eeq
We further make use of
\beq \bc
\mathcal{E}_{grav}^{\mu\nu}\delta_\xi g_{\mu\nu}
=2\nabla_\mu(\mathcal{E}_{grav}^{\mu\nu}\xi_\nu)+(\nabla_\mu T^{\mu\nu})\xi_\nu\\
\mathcal{E}_{EM}^\nu \delta_\xi A_\nu
=\nabla_\nu(\mathcal{E}_{EM}^\nu A_\sigma\xi^\sigma)+\xi^\sigma F_{\sigma\nu}\nabla_\mu F^{\mu\nu}\\
\xi_\nu\nabla_\mu T^{\mu\nu}=\xi^\sigma F_{\sigma\nu}\nabla_\mu F^{\mu\nu}
\ec \eeq
and obtain the off-shell divergence relation
\beq
\nabla_\mu\left(J^\mu-2\mathcal{E}_{grav}^{\mu\nu}\xi_\nu + \mathcal{E}_{EM}^\mu A_\sigma\xi^\sigma\right)=0.
\eeq
This gives the antisymmetric Noether charge tensor
\beq \label{anti_symm_charge} \bal
\nabla_\nu Q^{\mu\nu}=-J^\mu+2\mathcal{E}_{grav}^{\mu\nu}\xi_\nu - \mathcal{E}_{EM}^\mu A_\sigma\xi^\sigma\\
=-\Theta^\mu+\xi^\mu \mathcal{L}+2\mathcal{E}_{grav}^{\mu\nu}\xi_\nu - \mathcal{E}_{EM}^\mu A_\sigma\xi^\sigma,
\eal \eeq
with
\beq
Q^{\mu\nu}=\frac{1}{2\kappa^2}(\nabla^\mu\xi^\nu-\nabla^\nu\xi^\mu)+F^{\mu\nu}A_\sigma\xi^\sigma.
\eeq

Contracting \eqref{anti_symm_charge} with the future-directed unit normal $n^\mu$ to a background spatial slice $\Sigma$ and applying Stokes' theorem gives
\beq \label{Conserved_charge} \bal
E\equiv \int_\Sigma d^3x \sqrt{\gamma}n_\mu\nabla_\nu Q^{\mu\nu}
=\int_{\partial\Sigma} d^2x\sqrt{\sigma}n_\mu r_\nu Q^{\mu\nu}\\
=\int_\Sigma d^3x\sqrt{\gamma}n_\mu \left(\xi^\mu \mathcal{L}+2\mathcal{E}_{grav}^{\mu\nu}\xi_\nu - \mathcal{E}_{EM}^\mu A_\sigma\xi^\sigma\right),
\eal \eeq
where the boundary normal $r^\mu$ points toward the exterior of $\Sigma$. In the last equality $\Theta^\mu=0$ because it is generated by a the Killing vector $\xi^\mu$. We can keep explicit the surface dependence by denoting $E(r)$ as the surface integral on a sphere of radius $r$.

\begin{figure}
    \centering
    \includegraphics[width=0.5\linewidth]{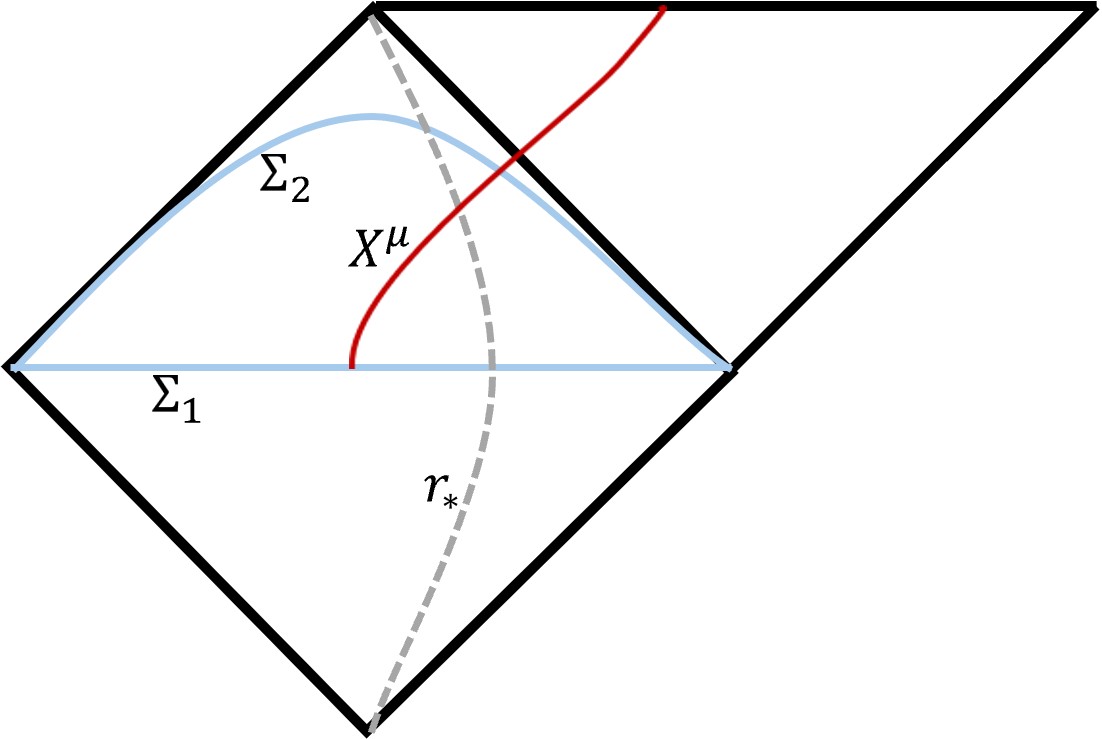}
    \caption{Penrose diagram of the RNdS spacetime. The blue lines, $\Sigma_{1,2}$, are the early and late time-slices. The grey line corresponds to $r=r_*$, the reference surface. The red line is the trajectory of the charged particle after its creation.}
    \label{fig:Penrose}
\end{figure}

We next evaluate the conserved charge for RNdS spacetimes with a propagating charged point particle. A particle explicitly breaks spherical symmetry, but on average, the black hole spacetime should remain spherically symmetric because the Schwinger production respects this symmetry. This means that one should think of the particle as a smeared spherical shell. A particle escaping the black hole will also break time translational symmetry so that there is no strict timelike Killing vector for the system. However, we will focus on an early time-slice $\Sigma_1$ where a particle is just being created at rest, and on a late time-slice $\Sigma_2$ where the particle leaves the cosmological horizon and approaches the future infinity (see Fig. \ref{fig:Penrose}). Near these two slices, the spacetime has approximate time translational symmetry. This means that the metric inside a reference sphere can be written as the RNdS metric. On slice $\Sigma_2$, we denote the metric as $\bar{g}_{\mu\nu}$, with $\bar{f}(r)=1-\frac{2GM'}{2}+\frac{G{Q'}^2}{4\pi r^2}-\frac{r^2}{\ell^2}$, and we will treat it as a background on which the particle propagates. The metric and gauge field on $\Sigma_1$ therefore are expressed as $g_{\mu\nu}=\bar{g}_{\mu\nu}+h_{\mu\nu}, A_\mu=\bar{A}_\mu+a_\mu$, where $h_{\mu\nu}, a_\mu$ are the effects on the metric and gauge field due to the charged particle.

On $\Sigma_2$ take $\xi^\mu=(1,0,0,0)$ and compute the surface charge on the background sphere at $r_*$. Since $\bar\nabla^\mu\xi^\nu=-\bar\nabla^\nu\xi^\mu=\bar g^{\mu\rho}\bar\Gamma^\nu_{\rho\sigma}\xi^\sigma$ and $\bar\Gamma^r{}_{tt}=\bar f\bar f'/2$, we find

\beq \bal
Q^{tr}=&-\frac{\bar f'}{2\kappa^2}+\frac{1}{2}(\bar A_t^2)'\\
=&-\frac{1}{2\kappa^2}\left(\frac{2G M'}{r^2}+\frac{2G {Q'}^2}{4\pi r^3}-\frac{2r}{\ell^2}\right),
\eal \eeq
and
\beq
E'(r_*)=\frac{M'}{2}+\frac{{Q'}^2}{8\pi r_*}-\frac{r_*^3}{2G \ell^2}.
\eeq

Next, We evaluate $E(r_*)$ on $\Sigma_1$. One the one hand, $E(r_*)=\frac{M}{2}+\frac{Q^2}{8\pi r_*}-\frac{r_*^3}{2G\ell^2}$ by using spherical symmetry and the RNdS metric. On the other hand, it can also be evaluated from the bulk integral in \ref{Conserved_charge}. To do this, we split the contribution of the particle from the background,
\beq \label{rel_conserved} \bal
E'(r_*)=&\int_{\Sigma_1} d^3x \sqrt{\bar{\gamma}}\bar{n}_\mu \left(\xi^\mu \bar{\mathcal{L}}+2\bar{\mathcal{E}}_{grav}^{\mu\nu}\xi_\nu-\bar{\mathcal{E}}_{EM}^\mu \bar{A}_\sigma\xi^\sigma\right)\\
+&\int_{\Sigma_1}d^3x\delta\left(\sqrt{\gamma}n_\mu\xi^\mu\mathcal{L}\right)+\int_{\Sigma_1}d^3x\sqrt{\bar{\gamma}}\bar{n}_\mu (T^{\mu\nu}_p\xi_\nu-j^\mu_p \bar{A}_\sigma\xi^\sigma).
\eal \eeq
Note that on-shell $\mathcal{E}_{grav}=\mathcal{E}_{EM}=0$, the first term is simply $E'$ by definition. With the presence of the charged particle, the equation of motion becomes
\beq \bc
G^{\mu\nu}+g^{\mu\nu}\Lambda-\kappa^2T^{\mu\nu}_\text{EM}=\kappa^2 T^{\mu\nu}_p\\
\nabla_\mu F^{\mu\nu}=j^\nu_p
\ec, \eeq
hence we replaced $\delta \mathcal{E}_{grav}^{\mu\nu},\delta \mathcal{E}_{EM}^\mu$ with the stress-energy tensor and electric current of the particle respectively for the third term in \ref{rel_conserved}.

The second term in \ref{rel_conserved} would generally require knowledge of the metric perturbation. The convenience one gains from having spherical symmetry and choosing the time-slice where it is nearly static is that the metric perturbation is simply given by $\delta f(r)=-\frac{2G\delta M}{r}+\frac{2Q'\delta Q}{r^2}$ to leading order. More specifically,
$\delta (\sqrt{\gamma}n_\mu \xi^\mu \mathcal{L})=\delta(\sqrt{-g}\mathcal{L})=\sqrt{-g}\nabla_\mu\theta^\mu$, where the terms proportional to the equations of motion vanish on the background and $\theta^\mu$ is the non-vanishing symplectic potential generated by the physical perturbation
\beq
\theta^\mu\equiv \frac{1}{2\kappa^2}(\bar{\nabla}_\nu h^{\mu\nu}-\bar{\nabla}^\mu h)-\bar{F}^{\mu\nu}a_\nu,
\eeq
where $h_{\mu\nu}=\text{diag}\left\{-\delta f,-f^{-2}\delta f,0,0\right\}$.
The second term in \ref{rel_conserved} is computed as
\beq \bal
~&\int_{\Sigma_1}d^3x\delta\left(\sqrt{\gamma}n_\mu\xi^\mu\mathcal{L}\right)=\int_{\Sigma_1}d^3x \sqrt{-g}\nabla_\mu \theta^\mu\\
=&-\int_{\Sigma_1}d^3x \left[\partial_0 (\sqrt{-g}\theta^0)+\partial_i(\sqrt{-g}\theta^i)\right]\\
=&-\int_{\partial\Sigma_1}d^2x\sqrt{\gamma}\theta^r.
\eal \eeq
Explicitly, $\theta^r=\frac{1}{2\kappa^2}\left[\frac{1}{\sqrt{-g}}\partial_\nu\left(\sqrt{-g}h^{r\nu}\right)+\Gamma^r_{\sigma\nu}h^{\sigma\nu}\right]-\bar{F}^{rt}a_0=\frac{\delta M}{8\pi r^2}-\frac{Q'\delta Q}{16\pi^2 r^3}$.

The remaining integral in \eqref{rel_conserved} is the particle's conserved Killing energy. Taking $\tau$ to be proper time, we have
\beq \bc
T^{\mu\nu}_p=m\int d\tau\,\dot X^\mu\dot X^\nu\,\delta^{(4)}(x-X(\tau))/\sqrt{-g}\\
j_p^\mu=q\int d\tau\,\dot X^\mu\,\delta^{(4)}(x-X(\tau))/\sqrt{-g}
\ec, \eeq
whose projections are
\beq \bc
n_\mu \xi_\nu T^{\mu\nu}_p=m\bar f^{3/2}\int d\tau\,\dot T^2\delta^{(4)}(x-X(\tau))/\sqrt{-\bar g}\\
n_\mu j_p^\mu=-q\sqrt{\bar f}\int d\tau\,\dot T\delta^{(4)}(x-X(\tau))/\sqrt{-\bar g}
\ec. \eeq
Here we write $T(\tau)=X^t(\tau)$. Integrating over $\Sigma_1$ gives
\beq \bal
~&\int_{\Sigma_1}d^3x\sqrt{\bar{\gamma}}\bar{n}_\mu (T^{\mu\nu}_p\xi_\nu+j^\mu_p \bar{A}_\sigma\xi^\sigma)\\
=&\int d\tau\,\delta(t-T(\tau))\dot T\int d^3x
\left(m\bar f\dot T-q\bar A_t\right)\delta^{(3)}\left(x^i-X^i(\tau)\right)\\
=&\left.\left(m\bar f\dot T-q\bar A_t\right)\right|_{X(\tau)}=\omega .
\eal \eeq
Combining the particle integral with the two surface charges in \eqref{rel_conserved} yields
\beq
M-M'=\omega.
\eeq
Meanwhile, $Q-Q'=q$ follows from Gauss's law. Thus the RNdS black hole after producing the charged particle has $M'=M-\omega$ and $Q'=Q-q$.

\section{Computation of ${\cal N}(x)$}
\label{app:one_loop}

We compute the transverse angular factor in the modeled spectral flux at
fixed Killing energy $\omega=\bar\omega+\epsilon m_\star x$ in the
zero-angular-momentum window $-1<x<1$. For a scalar spherical harmonic of angular momentum $n$,
the angular eigenvalue $K^2=n(n+1)$ enters the radial action through
$m^2\to m^2+K^2/r^2$. Let $I(\omega,K^2)$ denote the tunneling action
plus the horizon thermal terms, with $I(\omega,0)=I(\omega)$.
Using the leading radial WKB weight for each mode, we define the
transverse factor by
\beq
    \mathcal N(x)=
    \sum_{n=0}^{\infty}(2n+1)
    \exp\!\left[-I\bigl(\omega,n(n+1)\bigr)+I(\omega,0)\right].
    \label{eq:nariai-transverse-sum}
\eeq
Every term in this sum carries the same $\omega$. The energy width of an
individual angular channel depends on its effective mass. This construction
evaluates the angular factor only on the energy window specified above.

\paragraph{Angular sum.}
To quadratic order in transverse momentum the additional action is
$a(x)K^2$, where $a(x)$ is the derivative of the action with respect to
$K^2$ at fixed $\omega$. If many angular modes contribute, we may use
$dK^2=(2n+1)\,dn$ to write
\beq
    \mathcal N(x)\simeq\int_0^\infty dK^2\,e^{-a(x)K^2}
    =\frac{1}{a(x)}.
    \label{eq:nariai-transverse-gaussian}
\eeq
The thermal terms depend on $\omega$, the horizon potentials, and the
horizon temperatures. All are fixed in the angular derivative. The
tunneling term is
\beq
    I_{\rm tun}(\omega,K^2)=2\int_{r_L}^{r_R}\frac{dr}{f(r)}
    \sqrt{\left(m^2+\frac{K^2}{r^2}\right)f(r)
    -\left[\omega-q\Phi(r)\right]^2}.
\eeq
For turning points strictly between the horizons, the integrand
vanishes at both endpoints, so differentiating gives no endpoint term.
We obtain
\beq
    a(x)=\left.
    \frac{\partial I(\omega,K^2)}{\partial K^2}
    \right|_{\omega,\,K^2=0}
    =\int_{r_L}^{r_R}
    \frac{dr}{r^2\sqrt{m^2f(r)-[\omega-q\Phi(r)]^2}},
    \label{eq:nariai-transverse-radial-integral}
\eeq
where the limits are now the zero-angular-momentum turning points.
At a thermal threshold or where the turning points coalesce, the
coefficient is defined by continuity from the open interval with
distinct turning points. In the massless case we take the limit $m\to0^+$.

\paragraph{Near-Nariai expansion.}
Since $\Phi(r)\propto 1/r$ and the integration measure contains
$dr/r^2$, introduce
\beq
    z=\frac{r_{\cal O}}{\epsilon\ell_2}
       \left(1-\frac{r_{\cal O}}{r}\right),
    \qquad
    X=\frac{\omega-q\Phi_{\cal O}}{\epsilon m_\star}=x+{\cal O}(\epsilon).
\eeq
Then $dr/r^2=(\epsilon\ell_2/r_{\cal O}^2)\,dz$ and
$(\omega-q\Phi)/(\epsilon m_\star)=X+yz$ exactly.
Writing $h=\ell_2/r_{\cal O}-k/2$, the throat expansion
$f/\epsilon^2=1-u^2+\epsilon k u^3+{\cal O}(\epsilon^2)$ gives
$f/\epsilon^2=1-z^2-2\epsilon h z^3+{\cal O}(\epsilon^2)$.
Hence the dimensionless radicand in
Eq.~\eqref{eq:nariai-transverse-radial-integral} is
\beq
\bal
    P(z)&\equiv\frac{m^2f-(\omega-q\Phi)^2}{\epsilon^2m_\star^2}
    \\
    &=1-X^2-y^2-2Xyz-z^2-2\epsilon h(1-y^2)z^3
    +{\cal O}(\epsilon^2).
    \label{eq:nariai-transverse-radicand}
\eal
\eeq
It is convenient to keep the shifted turning points $z_L,z_R$ as the
integration limits. Their leading midpoint is $-Xy$. Factoring these
roots out of $P$ and matching the cubic and quadratic coefficients gives
\beq
    P(z)=(z_R-z)(z-z_L)
    \left[1+2\epsilon h(1-y^2)(z-2Xy)+{\cal O}(\epsilon^2)\right].
\eeq
This leaves two elementary moments. With
$d\mu=dz/[\pi\sqrt{(z_R-z)(z-z_L)}]$, a cosine substitution gives
\beq
    \int_{z_L}^{z_R}d\mu=1,\qquad
    \int_{z_L}^{z_R}z\,d\mu=\frac{z_R+z_L}{2}=-Xy+{\cal O}(\epsilon).
\eeq
In particular, the leading moment is independent of the separation
of the two turning points. Substituting in the radial integral yields
\beq
\bal
    a(x)&=\frac{\pi\ell_2}{r_{\cal O}^2m_\star}
    \int_{z_L}^{z_R}d\mu\,
    \left[1-\epsilon h(1-y^2)(z-2Xy)+{\cal O}(\epsilon^2)\right]
    \\
    &=a_0\left[1+3\epsilon\lambda x+{\cal O}(\epsilon^2)\right],
    \qquad a_0=\frac{\pi\ell_2}{r_{\cal O}^2m_\star},\qquad
    \lambda=y(1-y^2)h .
\eal
\eeq
Here $X$ can be replaced by $x$ in the term already proportional to $\epsilon$.

The angular continuum approximation requires $a_0\ll1$. The typical
mode in the integral has $K^2\sim 1/a_0$, hence
$K^2/(r_{\cal O}^2m_\star^2)\sim1/(\pi\ell_2m_\star)$.
For $\ell_2m_\star\gg1$, the typical angular contribution is small
relative to $m_\star^2r_{\cal O}^2$, as required for truncation at
quadratic order in transverse momentum. The expansion in $\epsilon$
uses this leading semiclassical accuracy and the leading radial WKB
weight.

\section{Instantaneous homogeneous discharge} \label{app:adiab_discharge}
Here we reanalyze the instantaneous discharge process studied in \cite{Montero:2019ekk}. In particular, we analyze whether the mass of the resulting homogeneous geometry exceeds the neutral Nariai mass. For the same choice of initial discharge surface, we show that this is not the case and the resulting geometry has a mass that is bounded to be smaller than that of neutral Nariai.

Following \cite{Montero:2019ekk}, we start with a homogeneous, spherically symmetric ansatz for the metric
\beq \label{eq:HomoMetric}
ds^2 = e^{-\varphi(\eta)}(-d\eta^2+a^2(\eta)dx^2)+e^{2\varphi(\eta)}d\Omega_2^2 ~,
\eeq
where we set $\ell=1$ and $r(\eta)=e^{\varphi(\eta)}$. We take the following (anisotropic) fluid ansatz for the stress tensor

\beq
T^\mu_{\,\,\,\nu} = \text{diag}\left(-\varrho, p_1, p_2, p_2\right) ~.
\eeq
For a particular choice of $a(\eta)$ and stress tensor this describes the dS$_2\times S^2$ Nariai limit of the RNdS black hole.

Indeed, starting from the near-horizon $\dS_2\times S^2$ geometry described in Sec.~\ref{sec:NearNariaiExp}, we can perform the coordinate transformation

\beq
\rho = \frac{a_0x}{\sqrt{r_N}}e^{\kappa(\eta-\eta_0)} ~, \quad \tau = \frac{\eta}{\sqrt{r_N}}-\frac{\ell_2}{2}\log\left(1-(a_0\kappa x)^2 e^{2\kappa(\eta-\eta_0)}\right) ~,
\eeq
with $\kappa^{-1}\equiv \sqrt{r_N}\ell_2$. This brings the metric into the form \eqref{eq:HomoMetric} upon identifying $a(\eta)=a_0e^{\kappa(\eta-\eta_0)}$ and taking $r=r_N$.

We are now interested in understanding how, starting from a Nariai black hole at $\eta=\eta_0$, this system evolves when we replace the electromagnetic stress tensor by that of radiation with $p_1=p_2=\varrho/3$. Using a dot to denote a time derivative with respect to $\eta$, conservation of the radiation stress tensor gives

\beq
\dot \varrho +\varrho\left(2\dot\varphi+\frac43\frac{\dot a}{a}\right) = 0 ~, \quad \Rightarrow \quad \varrho = \varrho_0\frac{e^{-2\varphi}}{a^{4/3}} =  \frac{\varrho_0}{r^2a^{4/3}} ~.
\eeq
Following \cite{Montero:2019ekk}, it is useful to write $r^2(\eta) = s(\eta)$. Then, the two dynamical equations of motion following from the Einstein equations and stress-tensor conservation are

\beq
\bal \label{eq:DynEqs}
\ddot s &= 3\sqrt{s}-\frac1{\sqrt{s}}\left(1+\frac{8\pi G_N \varrho_0}{3a^{4/3}}\right)~, \\
\frac{\ddot a}{a} &= \frac1{2s^{3/2}}\left(1-\frac{8\pi G_N\varrho_0}{a^{4/3}}+3s\right) ~.
\eal
\eeq
This agrees with \cite{Montero:2019ekk} when adjusting to their conventions up to an unimportant typo in their (3.66) that we correct.

The initial condition for the energy density is
\beq
\varrho(\eta_0)= \frac{Q^2}{32\pi^2r_N^4} ~, \quad \Rightarrow \quad \varrho_0 = \frac{Q^2}{32\pi^2r_N^2} ~,
\eeq
where we have chosen $a_0=1$ and $r_0=r_N$.  Using $8\pi G \, \varrho_0=1-3r_N^2$, $s_0=r_N^2$, and $\dot s(\eta_0)=0$, the first equation in \eqref{eq:DynEqs} gives

\beq
\ddot s(\eta_0) = -\frac{4(1-3r_N^2)}{3r_N} < 0 ~.
\eeq
Thus the sphere initially contracts for a charged initial solution, for which $1-3r_N^2>0$. Moreover, when $0<s\leq r_N^2$,

\beq
\ddot s = \frac{3s-1}{\sqrt{s}}-\frac{8\pi G \, \varrho_0}{3\sqrt{s}a^{4/3}} \leq -\frac{1-3r_N^2}{r_N} < 0 ~.
\eeq
Contraction does not reverse and
\beq
s(\eta) \leq r_N^2 - \frac{1-3r_N^2}{2r_N}(\eta-\eta_0)^2 ~.
\eeq
Consequently, the sphere collapses to a curvature singularity within a finite time.

What mass can be assigned to this collapsing geometry? In particular, \cite{Montero:2019ekk} argued that during this crunch the black hole discharges instantaneously while its mass is nearly unchanged. If so, this effectively results in a geometry with a mass that is larger than that of neutral Nariai. In the homogeneous model the electric energy is converted to radiation on the discharge slice, so the mass comparison must account for the radiation and its subsequent evolution.

The collapsing geometry has no timelike Killing vector that defines a conserved Killing energy. Spherical symmetry nevertheless supplies a quasi-local energy for each symmetry sphere, the Misner-Sharp mass \cite{Misner:1964je}. Subtracting the cosmological constant contribution gives

\beq
m_{\rm MS} = \frac{r}{2G}\left(1-\nabla_\mu r\nabla^\mu r-r^2\right) = \frac{\sqrt{s}(1-s)}{2G}+\frac{\dot s^2}{8G} ~,
\eeq
where the subtraction is $r^3/(2G \, \ell^2)$ before setting $\ell=1$. For a general RNdS solution we find

\beq
m_{\rm MS} = M - \frac{Q^2}{8\pi r} ~.
\eeq
The subtracted quasi-local mass approaches $M$ formally as $r\to\infty$. At finite radius it differs from $M$ by the exterior Coulomb contribution $Q^2/(8\pi r)$. For a neutral Nariai black hole

\beq
m_{\rm MS} = M_N(Q=0) = \frac1{3\sqrt{3}G} ~.
\eeq
We now compare the limiting mass of the homogeneous collapse to this value for a specified set of initial data.

The change in the mass is
\beq
\dot m_{\rm MS} = \frac{\dot s}{4G}\left(\ddot s+\frac{1-3s}{\sqrt{s}}\right) = -\frac{4\pi\varrho_0\dot r}{3a^{4/3}} ~.
\eeq
Since $\dot r<0$, the mass increases during the contraction. Integrating up to the limit $r\to0^+$ gives

\beq
\lim_{r\to0^+}m_{\rm MS} = \frac{r_N(1-r_N^2)}{2G}+\frac{4\pi\varrho_0}{3}\int_0^{r_N}\frac{dr}{a^{4/3}} ~,
\eeq
where the first term is the initial Misner-Sharp mass.

The integral depends on the initial data\footnote{For the additional initial radii we tested on the same slicing, we found the same ordering of the masses.}. We evaluate an upper bound for a black hole initially at the LN intersection. Here $s_0=1/4$, $\dot a(\eta_0)=\kappa=2$, and

\beq
\varrho_0 = \frac{1}{32\pi G} ~.
\eeq
To obtain a bound on the integral we then split it as
\beq
\int_0^{r_N}\frac{dr}{a^{4/3}} = \int_{0}^{r_{\rm cut}}\frac{dr}{a^{4/3}}+\int_{r_{\rm cut}}^{r_N}\frac{dr}{a^{4/3}} ~,
\eeq
where $r_{\rm cut}$ is an integration cutoff. Since $\dot a>0$ and $\ddot a >0$ while $r(\eta)$ decreases, $a(r)$ is a positive and decreasing function of $r$. Hence,

\beq
\int_{0}^{r_{\rm cut}}\frac{dr}{a^{4/3}} \leq \int_{0}^{r_{\rm cut}}\frac{dr}{a(r_{\rm cut})^{4/3}} = \frac{r_{\rm cut}}{a(r_{\rm cut})^{4/3}} ~.
\eeq

By numerically solving \eqref{eq:DynEqs} for $r_{\rm cut}=3/10$ we obtain the bound (using $r_N=1/2$)

\beq
\int_0^{1/2}\frac{dr}{a^{4/3}} \leq \frac{r_{\rm cut}}{a(r_{\rm cut})^{4/3}}+\int_{r_{\rm cut}}^{1/2}\frac{dr}{a^{4/3}} \simeq 0.08595857 ~.
\eeq

We therefore find that the limiting Misner-Sharp mass during the contraction obeys the bound (setting $G =1$)

\beq
\lim_{r\to0^+}m_{\rm MS} = \left.\frac{r_N(1-r_N^2)}{2}\right|_{r_N=\frac12}+\frac1{24}\int_0^{1/2}\frac{dr}{a^{4/3}} \lesssim 0.19108161 ~,
\eeq
which is smaller than the mass of neutral Nariai

\beq
M_N(Q=0) = \frac1{3\sqrt{3}} \simeq 0.19245009 ~.
\eeq
Thus, for the expanding constant-$\eta$ discharge slice at the LN intersection, the vacuum-subtracted Misner-Sharp mass stays below the neutral Nariai mass throughout the contraction. A crunch can therefore occur in this model even when the quasi-local mass stays below that threshold.

We stress that this conclusion could be different if we choose a different initial discharge surface.\footnote{In fact, we checked that choosing the time-symmetric slice of the global Nariai geometry at the LN intersection does lead to a mass above neutral Nariai. This highlights the importance of carefully specifying the details of the discharge, including the quantum state.} Replacing the electromagnetic stress tensor by that of radiation might universally lead to a crunch, as \cite{Montero:2019ekk} argued using singularity theorems, but we showed that the resulting geometry is not guaranteed to have a mass that lies above neutral Nariai. Hence, the crunch observed in this model is not global, but more appropriately thought of as the interior of a black hole.

\bibliographystyle{utphys}
\bibliography{references}

\end{document}